\documentclass[12pt]{article}
\usepackage[margin=1in]{geometry}
\usepackage{amsmath,amssymb,amsthm,booktabs,mathtools}
\usepackage[OT1]{fontenc}
\usepackage[utf8]{inputenc}
\usepackage{txfonts}
\usepackage{indentfirst}
\usepackage[round]{natbib}
\usepackage[colorlinks,linkcolor=blue,citecolor=blue,urlcolor=blue,bookmarksnumbered]{hyperref}
\hypersetup{pdftitle={Robust hedging of variance-budget claims with fixed-date variance options},pdfauthor={Wenqing Zhang}}
\numberwithin{equation}{section}
\newtheorem{theorem}{Theorem}[section]
\newtheorem{lemma}[theorem]{Lemma}

\newtheorem{proposition}[theorem]{Proposition}
\renewcommand\arraystretch{1.3}
\newcommand{\E}{\mathbb E}\newcommand{\R}{\mathbb R}\newcommand{\PP}{\mathcal P}\newcommand{\FF}{\mathcal F}
\newcommand{\CC}{\mathcal C}\newcommand{\one}{\mathbf 1}\newcommand{\Law}{\operatorname{Law}}\newcommand{\osc}{\operatorname{osc}}
\newcommand{\W}{W_{\infty}}
\newcommand{\lawref}[2]{\href{https://doi.org/#1}{#2}}
\allowdisplaybreaks[2]
\usepackage{graphicx,pict2e,xcolor}
\begin{document}
\title{Robust hedging of variance-budget claims with fixed-date variance options}
\author{Wenqing Zhang\thanks{College of Mathematical Sciences, China Three Gorges University, China. E-mail: \href{mailto:wqzhang1025@163.com}{wqzhang1025@163.com}.}}
\date{}
\maketitle

\begin{abstract}
A timer claim expires when the accumulated variance of a stock reaches a given budget. Stock trading then ends, while variance options are held to fixed settlement dates. We characterize the joint laws of maturity and stock price for finitely many maturities and determine which maturity laws admit calibration when the options settle at or after the latest maturity. For options settling strictly later, we compare continuous variance with sums of squared log returns. Under an interior condition on quotes and attainable expectations, the largest calibrated expectation converges to the continuous superhedging price. On every sufficiently fine grid, however, the sampled options leave the stock-only superhedging price unchanged. For an equity coupon at historical SPX quotes we obtain the sampled hedging interval on every common finite grid and verify calibration on four specified schedules.
\end{abstract}

\section{Introduction}

A timer option expires when the accumulated variance of the stock reaches a prescribed budget. The faster variance accrues, the earlier the option expires. Let $S$ be a positive continuous local martingale with initial value $S_0>0$, and suppose that the rate of $A_t=[\log S]_t$ is bounded above and bounded away from zero. At the expiry time $R=\inf\{t:A_t=B\}$ for a budget $B>0$, the Brownian time change gives $\log(S_R/S_0)\sim N(-B/2,B)$. Thus the law of $S_R$ is known. Even at zero interest, however, the price of the coupon
\begin{equation}\label{eq:coupon}
 H=R\one_{\{S_R\ge K\}},\qquad K>0,
\end{equation}
also depends on how often a high stock price coincides with a late expiry.

The use of quadratic variation as a trading clock goes back to Bick~\citeyearpar{Bick}. Bernard and Cui~\citeyearpar{BernardCui} and Liang et al.~\citeyearpar{LLT} price timer options under stochastic volatility. Li and Mercurio~\citeyearpar{LiMercurio} approximate finite-maturity prices using the distribution of the time to exhaust the budget. Zeng and Kwok~\citeyearpar{ZK} monitor the budget at discrete dates, and Ha et al.~\citeyearpar{HaKimYoon} consider path-dependent claims. We keep the budget continuously monitored and ask how much information about the joint law of $R$ and $S_R$ can be inferred from variance derivatives with fixed settlement dates.

One approach to variance derivatives is to bound their prices using other traded options. Carr and Lee~\citeyearpar{CL} study hedges for variance options, Cox and Wang~\citeyearpar{CW} construct lower bounds using Root's embedding, and Davis et al.~\citeyearpar{DOR} bound weighted variance swap prices using puts. Here the variance derivatives themselves enter the hedge. Their payments depend on how variance is measured. Broadie and Jain~\citeyearpar{BJ} and Jarrow et al.~\citeyearpar{JKLP} study the effect of sampling on swap prices. Hobson and Klimmek~\citeyearpar{HK} derive model-independent hedges for variance swaps, and Griessler and Keller-Ressel~\citeyearpar{GK} compare quadratic variations in convex order.

In robust pricing, Dolinsky and Soner~\citeyearpar{DS} and Hou and Ob\l{}\'oj~\citeyearpar{HO} relate semi-static hedging costs to calibrated martingale laws. Bayraktar and Zhou~\citeyearpar{BZ} and Cox et al.~\citeyearpar{CHO} study trading restrictions. Aksamit et al.~\citeyearpar{ADOT} and Guo and Ob\l{}\'oj~\citeyearpar{GO} examine the role of information at exercise for American claims. Choulli and Lepinette~\citeyearpar{CLep} study superhedging in a discrete-time market stopped at a random time. In the present market only stock trading stops at $R$. The seller holds the variance derivatives to settlement and may borrow at zero interest. A payment due at $R$ can therefore be financed out of future receipts only to the extent that they are guaranteed at $R$.

Consider a variance call with strike $B$ settling at $T$ after every possible expiry. If $v_->0$ is the lower variance rate, then $(A_T-B)^+\ge v_-(T-R)$. Holding $1/v_-$ calls covers a payment of $T-R$ at expiry. If the call settles on a finite sum of squared log returns, a constant variance rate after expiry allows all remaining returns to be arbitrarily small with positive conditional probability. Convergence of the expected call payment as the sampling interval decreases does not answer the hedging question. Does the cost of covering the timer claim also converge?

We show that the two hedging costs can remain strictly apart. Suppose a finite family of variance derivatives with continuous piecewise affine payoffs settles strictly after the latest expiry. Under the interior condition of Theorem~\ref{thm:portfoliolimit}, the largest calibrated expectation of a bounded continuous claim converges to its continuous superhedging price as the mesh tends to zero. On every sufficiently fine grid, however, the sampled derivatives leave the stock-only superhedging price unchanged. The limiting gap vanishes for all such claims precisely when each permitted maturity, taken separately, is consistent with the continuous quotes.

To identify the gap, we characterize the maturity laws available before and after calibration. In distribution-constrained stopping one prescribes the law of a stopping time, as in Bayraktar and Miller~\citeyearpar{BM}, Beiglb\"ock et al.~\citeyearpar{BEES} and K\"allblad~\citeyearpar{Kallblad}. Here $R$ is the value at variance time $B$ of an adapted clock with bounded speed. We determine how the range of possible dates must narrow as variance accrues. For finitely many dates, measure splitting gives the joint laws and backward recursion gives the price. If no variance derivative settles before the latest expiry, every model up to $R$ with a compatible maturity law admits a calibrated extension.

Section~\ref{sec:market} gives the trading rules and the pricing formula for continuous variance. Section~\ref{sec:reach} treats maturity laws and calibration. Section~\ref{sec:discrete} establishes the results for sampled variance. Section~\ref{sec:replay} uses SPX quotes to bound the mean maturity and the price of~\eqref{eq:coupon}. Section~\ref{sec:conclusion} concludes.

\section{Stock trading and fixed-date variance options}\label{sec:market}

\subsection{Clocks and trading strategies}
Fix $B>0$, $d\ge1$ and $0<\alpha<\beta$. Write $\ell=\beta-\alpha$, $I=[\alpha B,\beta B]$, $v_-=1/\beta$ and $v_+=1/\alpha$. For $D\ge B$ let $\CC_D$ consist of the real continuous functions on $[0,D]$ with $c(0)=0$ and
\begin{equation}\label{eq:speeds}
 \alpha(v-u)\le c(v)-c(u)\le\beta(v-u),\qquad 0\le u\le v\le D.
\end{equation}
All path spaces carry the uniform norm and their Borel fields. On
$\Omega_D=C_0([0,D],\R^d)\times\CC_D$, where the first coordinate also starts at zero, denote the coordinates by $(W,C)$ and their raw filtration by $(\FF^0_u)$. We use the usual augmentation $(\FF_u)$ under each law for conditional probabilities. Models are laws under which $W$ is standard Brownian motion in the joint filtration. A construction on a larger filtered space gives such a law whenever $W$ is Brownian there and $C$ is adapted. In particular, independent randomization is allowed.

Fix a nonempty compact set $G\subset I$ of permitted maturities. Write $R=C_B$ and let $\PP_G$ be the models on $\Omega_B$ with $R\in G$ almost surely. We use $\PP=\PP_I$. A restriction to $G$ applies to every model in which a hedge is required. A quote, by contrast, restricts only the models used for calibration. For example, every probability $\nu$ on $G$ occurs as a maturity law under $\PP_G$ by drawing $R\sim\nu$ independently of $W$ and taking $C_u=uR/B$ up to $B$.

For $s_i>0$ the discounted stock prices are
\begin{equation}\label{eq:stock}
 X^i_u=s_i\exp(W^i_u-u/2),\qquad S^i_t=X^i_{A_t},\qquad A=C^{-1}.
\end{equation}
We use $1\le i\le d$ and $0\le t\le C_D$. Interest and dividends vanish. Extend the inverse by $A_t=D$ for $t>C_D$. Then $A_t$ is a stopping time in variance time since $\{A_t\le u\}=\{t\le C_u\}$ for $u<D$. Thus $[\log S^i]_t=A_t$ up to $C_D$, with $v_-\le\dot A_t\le v_+$ almost everywhere. The cross-variations vanish for distinct stocks. In particular $R$ and the past of $C$ are observable from the stock paths. Conversely, starting with positive continuous local martingales whose stochastic logarithms have bracket matrix $A_t\mathrm{Id}_d$, the inverse time change and L\'evy's characterization give~\eqref{eq:stock}.

Stock trading ends at $R$, or equivalently at variance time $B$. A strategy $\phi$ is a single $(\FF^0_u)$-predictable process integrable with respect to $X$ under every $P\in\PP_G$. Its gain
\[
 (\phi\cdot X)_u=\sum_{i=1}^d\int_0^u\phi^i_v\,dX^i_v,\qquad 0\le u\le B,
\]
must be bounded below, simultaneously in $u$, by one finite constant under every such law. The gain is then a supermartingale under each law. For a reward $J$ defined on $\Omega_G=\{(w,c)\in\Omega_B:c(B)\in G\}$ put
\begin{equation}\label{eq:stockonly}
 \pi_G^0(J)=\inf\{x:\exists\,\phi,\ x+(\phi\cdot X)_B\ge J\quad\PP_G\text{-q.s.}\}.
\end{equation}
Here and below quasi-surely means almost surely under each of the indicated laws. Static contracts and their payment dates will be specified separately.

\subsection{A common stock hedge}

Biagini et al.~\citeyearpar{BBKN} give a superhedging theorem for continuous prices under model uncertainty. Beiglb\"ock et al.~\citeyearpar{BCHPP} and Bartl et al.~\citeyearpar{BKN} study pathwise superhedging. We construct an approximate hedge common to all admissible clocks. The residual claim can be unbounded below when a sampled contract has already secured a large payment.

\begin{lemma}\label{lem:lag}
The set $\PP_G$ is convex and weakly compact. If $J$ is upper semicontinuous on $\Omega_G$, bounded above and integrable under every $P\in\PP_G$, then
\begin{equation}\label{eq:stockmax}
 \pi_G^0(J)=\max_{P\in\PP_G}\E_P J.
\end{equation}
\end{lemma}
\begin{proof}
Tightness follows from the fixed Wiener marginal and the compactness of $\CC_B$ by Arzel\`a--Ascoli. For $s<t$ and $\xi\in\R^d$, the identities
\[
 \E_P[f\exp(i\xi\cdot(W_t-W_s))]
 =\E_P[f]\exp(-|\xi|^2(t-s)/2)
\]
for bounded continuous functions $f$ of the joint past through $s$ are linear and weakly closed. A monotone class argument gives independence from $\FF_s^0$, and continuity of $W$ gives the same property after right-continuous augmentation by taking times decreasing to $s$. The support constraint is closed. This proves the first assertion, also on any longer interval $[0,D]$. Taking expectations gives the lower bound in~\eqref{eq:stockmax}.

First let $G=I$ and $J$ be bounded and Lipschitz on $\Omega_B$ with constant $K$ for the sum of the two uniform distances. Take $u_k=kh$, $h=B/N$. For speeds $\mathbf a=(a_0,\ldots,a_{N-1})$ in $[\alpha,\beta]$ let $c^{\mathbf a}$ integrate these speeds on the successive intervals. For $\mathbf x=(x_0,\ldots,x_N)$ with $x_0=0$, let $w^{\mathbf x}$ interpolate the observations linearly. Write $\gamma_t$ for the centred Gaussian law with covariance $t\mathrm{Id}_d$, $\gamma_0=\delta_0$, and $P_tg(x)=\int g(x+z)\,\gamma_t(dz)$.
Set $v_N(\mathbf a,\mathbf x)=J(w^{\mathbf x},c^{\mathbf a})$. Given the first $k$ speeds and observations through $x_k$, put
\begin{equation}\label{eq:step}
 v_k(\mathbf a,\mathbf x)
 =\max_{\alpha\le a\le\beta} P_h[g_{k,a}](x_k),\qquad
 g_{k,a}(y)=v_{k+1}((\mathbf a,a),(\mathbf x,y)).
\end{equation}
The shorter vectors in this formula refer to the observed history. Continuity follows by induction from dominated convergence and compactness. Maximizers up to any positive error can be chosen measurably by testing a countable dense set of speeds. Implementing these choices successively on a Brownian space produces an adapted polygonal clock. If $W^{(N)}$ interpolates the Brownian observations, set
\[
 e_N=\min\{2\|J\|_\infty,K\|W-W^{(N)}\|_\infty\},
 \qquad m_N=\E_{\mathbb W}e_N ,
\]
where $\mathbb W$ is Wiener measure. The sum of the selection errors can be made arbitrarily small, so $v_0(\varnothing,(0))\le\sup_{P\in\PP}\E_P J+m_N$.

For an arbitrary observed clock choose $a_0=\alpha$ and $a_k=(C_{u_k}-C_{u_{k-1}})/h$ for $1\le k<N$. The resulting clock $D'=c^{\mathbf a}$ satisfies
\begin{equation}\label{eq:lag}
 D'_{u_k}=\alpha h+C_{u_{k-1}}\quad(k\ge1),\qquad
 \|D'-C\|_\infty\le2\ell h .
\end{equation}
Indeed the error is at most $\ell h$ at a grid point and increases by at most $\ell h$ on the next interval. Each chosen speed is known when the interval starts.

At $u_k$ retain the difference $v_k-P_hg_{k,a_k}(W_{u_k})\ge0$ in cash. With the remaining capital hold
\[
 \phi^i_u=\frac{\partial_i P_{u_{k+1}-u}g_{k,a_k}(W_u)}{X^i_u},
 \qquad u_k<u<u_{k+1}.
\]
The dependence on past observations is Borel. Setting the holdings to zero at the deterministic grid points gives a raw predictable process. Conditional on the past at $u_k$, the heat value is a bounded martingale. The heat equation, It\^o's formula and $dX^i_u=X^i_u\,dW^i_u$ give its gain up to $u_{k+1}-\varepsilon$. Boundedness and the It\^o isometry give square integrability of the Brownian integrand up to $u_{k+1}$, where the value is $g_{k,a_k}(W_{u_{k+1}})$ by continuity. Induction gives terminal wealth at least $J(W^{(N)},D')$ and wealth at least $-\|J\|_\infty$ throughout.

It remains to cover $e_N$. Brownian martingale representation gives $e_N=m_N+\int_0^B\xi_u\cdot dW_u$ on Wiener space. One may take a raw predictable version of $\xi$ by approximating in $L^2(du\,d\mathbb W)$ by elementary predictable processes and taking an almost everywhere convergent subsequence, set to zero where it fails to converge. The same approximation has the same error under every joint law. Hence the integral identity holds under each law and the wealth process, a conditional expectation of $e_N$, stays nonnegative. Holding $\xi^i/X^i$ replicates this error. Adding also $2K\ell h$ in cash covers $J(W,C)$ at total cost at most $\sup_{P\in\PP}\E_P J+2m_N+2K\ell h$. Bounded convergence gives $m_N\to0$.

Finally extend $J$ by $-\infty$ off the closed set $\Omega_G$. For the path metric $d_\Omega$ the functions
\[
 J_n(x)=\max\{-n,\ \sup_{z\in\Omega_G}(J(z)-n d_\Omega(x,z))\}
\]
are bounded Lipschitz and decrease to the extension. Indeed a point contributing within a fixed finite error at large $n$ must approach $x$ if the supremum stays bounded below. Upper semicontinuity then gives the assertion. Hedges of $J_n$ on $\Omega_B$ cover $J$ on $\Omega_G$. Choose maximizing laws for $J_n$ in $\PP$ and pass to a weakly convergent subsequence with limit $P$. For fixed $k$ and $n\ge k$, the maximizer $P_n$ satisfies $\E_{P_n}J_n\le\E_{P_n}J_k$. The right side tends to $\E_P J_k$ along the subsequence. Letting $k$ increase gives the upper bound $\E_P J$. This limit law must belong to $\PP_G$, since the values dominate $\E_{P'}J$ for any $P'\in\PP_G$. This proves~\eqref{eq:stockmax}.
\end{proof}

\subsection{Settlement of options on continuous variance}\label{sec:fixed}
Let $0<T_1<\cdots<T_m$ be the distinct settlement dates of $p$ instruments. Instrument $k$ pays $F_k=g_k(A_{T_{j(k)}})$, where $1\le j(k)\le m$ and $g_k$ is continuous on $[0,\infty)$. Take $\bar B$ to be a positive integer multiple of $B$ with $\alpha\bar B\ge T_m$. Denote the models on $\Omega_{\bar B}$ with $R\in G$ by $\mathcal M_G$. For an extended clock $\bar c$ let $c=\bar c|_{[0,B]}$ and let $F(\bar c)$ be the vector of payments. For a vector $z=(z_1,\ldots,z_m)$ of variances we write $g(z)=(g_k(z_{j(k)}))_{k=1}^p$. Thus $F(\bar c)=g(z)$ for $z_j=\bar c^{-1}(T_j)$.

At inception a static position $\theta\in\R^p$ costs
\begin{equation}\label{eq:cost}
 q(\theta)=\max_{z\in\mathfrak Q}\theta\cdot z
 =\sum_{k=1}^p(a_k\theta_k^+-b_k\theta_k^-),\qquad
 \mathfrak Q=\prod_{k=1}^p[b_k,a_k],
\end{equation}
where $\theta_k^\pm=\max(\pm\theta_k,0)$ and $b_k\le a_k$ are finite bids and asks. If $a_k=b_k$, the payment is traded in either direction at a single price. Positions are held to settlement. All receipts and payments pass through the same zero-interest account. Borrowing is allowed without an interim collateral requirement, and the final balance must be nonnegative. The lower bound on the stock gain remains in force.

For a bounded continuous claim $H$ on $\Omega_G$ paid at $R$, the seller's price $\pi^{\rm cont}(H)$ is the infimum of $x$ for which some $\theta$ and admissible $\phi$ satisfy
\begin{equation}\label{eq:cashledger}
 x-q(\theta)+(\phi\cdot X)_B+\theta\cdot F(C)\ge H
 \qquad\mathcal M_G\text{-q.s.}
\end{equation}
When evaluating $H$ or the stock gain we restrict both coordinates to $[0,B]$. Thus the stock strategy is chosen from the class in~\eqref{eq:stockonly}. The buyer's price is $-\pi^{\rm cont}(-H)$. The calibrated laws are those $P\in\mathcal M_G$ with $\E_P F\in\mathfrak Q$. We use the same price definitions for bounded Borel claims when treating indicators below.

\begin{theorem}\label{thm:calendar}
For a fixed position the guaranteed total receipt is
\begin{equation}\label{eq:L}
 L_\theta(c)=\min_{\bar c\in\CC_{\bar B}:\ \bar c|_{[0,B]}=c}
                    \theta\cdot F(\bar c).
\end{equation}
More precisely, \eqref{eq:cashledger} holds if and only if
$x-q(\theta)+(\phi\cdot X)_B\ge H-L_\theta(C)$ $\PP_G$-quasi-surely.
If a calibrated model exists, then
\begin{align}
 \pi^{\rm cont}(H)
 &=\inf_{\theta\in\R^p}\{q(\theta)+\pi_G^0(H-L_\theta)\}\notag\\
 &=\max_{P\in\mathcal M_G:\ \E_P F\in\mathfrak Q}\E_P H.\label{eq:dateoptions}
\end{align}
\end{theorem}
\begin{proof}
The inverse clocks satisfy
$\|\bar c_1^{-1}-\bar c_2^{-1}\|_{\infty,[0,T_m]}
 \le\|\bar c_1-\bar c_2\|_\infty/\alpha$
by~\eqref{eq:speeds}. Hence $F$ is continuous and bounded. Every extension is obtained by adding to $c(B)$ a path of future increments starting from zero and satisfying~\eqref{eq:speeds} on $[0,\bar B-B]$. This compact set is independent of $c$. The minimum exists, and $L_\theta$ is continuous by appending identical increments to nearby histories.

The inequality at $B$ implies~\eqref{eq:cashledger}. Conversely, select the first member of a countable dense set of future paths giving a receipt within $\varepsilon$ of the minimum. This selection is Borel in $c$. For any $P\in\PP_G$ append the selected increments and independent Brownian increments at $B$. The resulting model is in $\mathcal M_G$ and has the same stock gain up to $B$. Applying~\eqref{eq:cashledger} and letting $\varepsilon\downarrow0$ proves necessity. The same construction and Lemma~\ref{lem:lag} give
\[
 \pi_G^0(H-L_\theta)
 =\max_{P\in\mathcal M_G}\E_P[H-\theta\cdot F].
\]
Apply the minimax theorem of \citet{Sion} on the compact convex set $\mathcal M_G$ and $\R^p$. For a fixed expectation vector $z$, $\inf_\theta(q(\theta)-\theta\cdot z)$ equals zero on $\mathfrak Q$ and $-\infty$ elsewhere by separation and scaling. This proves~\eqref{eq:dateoptions}.
\end{proof}

All positions in~\eqref{eq:L} use a single continuation. For $T_j\le R$ the corresponding receipt is already known. For $T_j>R$ the possible values of $A_{T_j}$ fill $[B+v_-(T_j-R),B+v_+(T_j-R)]$. A long call guarantees the call payoff at the lower endpoint. A short call requires the payoff at the upper endpoint as a reserve. With several dates one must impose the rate bounds between successive dates as well.

\section{Maturity laws and calibration}\label{sec:reach}

\subsection{A criterion for attainable maturities}

We first characterize attainable dates without quotes. The speed bounds~\eqref{eq:speeds} restrict the range of maturities still possible at each time. This condition also suffices to construct the clock. For a bounded random variable $R$ and a sub-$\sigma$-field $\mathcal G$, let $U(R\mid\mathcal G)$ be the least $\mathcal G$-measurable upper bound, up to null sets, and let $L(R\mid\mathcal G)$ be the greatest $\mathcal G$-measurable lower bound, up to null sets. Write $\osc(R\mid\mathcal G)=U(R\mid\mathcal G)-L(R\mid\mathcal G)$.

\begin{theorem}\label{thm:reach}
On a filtered probability space with all $\FF_B$-null sets in $\FF_0$ let $R$ be bounded and $\FF_B$-measurable. There is a continuous adapted $C$ with paths in $\CC_B$ and $C_B=R$ a.s. if and only if $R\in I$ a.s. and
\begin{equation}\label{eq:width}
 \osc(R\mid\FF_u)\le\ell(B-u)\quad\text{a.s. for each rational }0\le u<B.
\end{equation}
For any such clock the inequality also holds at every stopping time $\sigma\le B$, with $u$ replaced by $\sigma$ and $\FF_u$ by $\FF_\sigma$.
\end{theorem}
\begin{proof}
The pathwise increment bounds hold simultaneously in both time arguments. In particular,
$C_\sigma+\alpha(B-\sigma)\le R\le C_\sigma+\beta(B-\sigma)$, and the two bounds are $\FF_\sigma$-measurable by continuity and adaptedness. Conditional essential bounds give necessity at each stopping time. Conversely, put $T=R-\alpha B$. Choose versions $U_q=U(T\mid\FF_q)$ and $L_q=L(T\mid\FF_q)$ for $q\in\mathbb Q\cap[0,B)$. For each rational pair $q<q'$ the nesting of the sigma fields gives $U_{q'}\le U_q$ and $L_q\le L_{q'}$ almost surely. Intersect the events for all pairs with those for $L_q\le T\le U_q$, \eqref{eq:width} and $T\in[0,\ell B]$. All subsequent pathwise comparisons use this one event of probability one. Then $0\le T\le\ell B$ and $U_q-\ell(B-q)\le L_q\le T$. Define $D_0=0$ and
\begin{equation}\label{eq:clock-construct}
 D_u=\sup_{q\in\mathbb Q,\,0\le q<u}\big(U_q-\ell(B-q)\big)^+,\qquad 0<u\le B.
\end{equation}
This process is adapted and nondecreasing. For $f(q)=(U_q-\ell(B-q))^+$, monotonicity of $U_q$ gives $f(q')-f(q)\le\ell(q'-q)$ for $q<q'$ and $f(0)=0$. For $0<u<v$ and rational $q'\in[u,v)$, letting $q\uparrow u$ yields $f(q')\le D_u+\ell(q'-u)$. Taking suprema gives $D_v-D_u\le\ell(v-u)$, also at $u=0$ by $f(q')\le\ell q'$. Finally $D_B\le T$ and $U_q\ge T$ gives $D_B\ge T$ as $q\uparrow B$. Thus $C_u=\alpha u+D_u$ has the required increments and terminal value. Set $C_u=\alpha u$ on the exceptional null set.
\end{proof}

When $R$ has finite support, \eqref{eq:width} gives information at particular deterministic times. Suppose $r_i<r_j$ are two support points. For $\ell(B-u)<r_j-r_i$, no interval of possible maturities given by the clock at $u$ can contain both. Hence
\begin{equation}\label{eq:exclusive}
 P(C_B=r_i\mid\FF_{s_{ij}})\,P(C_B=r_j\mid\FF_{s_{ij}})=0\quad\text{a.s.},\qquad s_{ij}=B-(r_j-r_i)/\ell.
\end{equation}
To obtain the equality at $s_{ij}$ itself, choose $q_k\downarrow s_{ij}$ strictly from above. Reverse martingale convergence sends each conditional probability at $q_k$ to its conditional probability given $\bigcap_k\FF_{q_k}=\FF_{s_{ij}}$ in the right-continuous augmentation. Their product is zero at every $q_k$ and hence in the limit. Brownian increments remain independent of the augmented past. In particular, at $s_{ij}=0$ the field $\FF_0=\bigcap_{t>0}\FF_t$ can contain the outcome of an independent initial draw, but remains independent of the Brownian path.

\subsection{Joint laws and prices for finitely many dates}\label{sec:finite}

For a probability $\nu$ on $I$ write $\PP(\nu)=\{P\in\PP:\Law_P(R)=\nu\}$ and $V_\nu(H)=\max_{P\in\PP(\nu)}\E_P H$ for bounded continuous $H$. Compactness gives the maximum. The upper value for a prescribed law can equivalently be obtained by allowing all continuous duration payoffs $f(R)$ to trade at $\nu(f)=\int f\,d\nu$. Indeed,
\begin{equation}\label{eq:minimax}
 \inf_{f\in C(I)}\{\nu(f)+\pi_I^0(H-f(R))\}=V_\nu(H),
\end{equation}
by Lemma~\ref{lem:lag} and Sion's theorem. In fact, if $P\in\PP$ has a different maturity law, some continuous $f$ has $\E_P f(R)>\nu(f)$. Scaling $f$ gives infimum $-\infty$ for this $P$.

Let $\nu=\sum_{i=1}^n p_i\delta_{r_i}$ with $\alpha B\le r_1<\cdots<r_n\le\beta B$, $p_i>0$ and $\sum_i p_i=1$. Write $h_i(x)=h(r_i,x)$ and $V_\nu(h)=V_\nu(h(R,W_B))$. Index the consecutive sets of dates by $[i,j]=\{i,\ldots,j\}$ and put
\begin{equation}\label{eq:node}
 s_{ij}=B-(r_j-r_i)/\ell,\quad
 c_{ij}=r_i-\alpha(B-s_{ij})=r_j-\beta(B-s_{ij}).
\end{equation}
In particular $(s_{ii},c_{ii})=(B,r_i)$. Fix $\lambda\in\R^n$ and start with $J_{ii}=h_i-\lambda_i$. Having excluded one endpoint at $s_{ij}$, we may wait until the corresponding child time to exclude the next. This suggests the recursion
\begin{equation}\label{eq:rec}
 J_{ij}(x)=\max\!\left\{
 P_{s_{i,j-1}-s_{ij}}J_{i,j-1}(x),\
 P_{s_{i+1,j}-s_{ij}}J_{i+1,j}(x)\right\},\qquad i<j.
\end{equation}

To recover the joint law along with the value, start with $m_{1n}=\gamma_{s_{1n}}$. In decreasing order of $j-i>0$, split each incoming measure $m_{ij}=m_{ij}^L+m_{ij}^R$ into two nonnegative measures. Add
\begin{align*}
 m^L_{ij}*\gamma_{s_{i,j-1}-s_{ij}}&\quad\text{to the measure at }[i,j-1],\\
 m^R_{ij}*\gamma_{s_{i+1,j}-s_{ij}}&\quad\text{to the measure at }[i+1,j].
\end{align*}
At each child, sum the contributions of all its parents. Denote by $J^L_{ij}$ and $J^R_{ij}$ the two continuations inside the maximum in~\eqref{eq:rec}.

\begin{theorem}\label{thm:rec}
For $G=\{r_1,\ldots,r_n\}$ the attainable joint measures $P(W_B\in dx,R=r_i)$ are exactly the leaf measures $m_{ii}(dx)$ of the preceding construction. For bounded continuous $h$ on $I\times\R^d$,
\begin{align}
 \max_{P\in\PP_G}\E_P[h(R,W_B)-\lambda(R)]
   &=P_{s_{1n}}J_{1n}(0),\quad \lambda(r_i)=\lambda_i,\label{eq:penalized}\\
 V_\nu(h)&=\min_{\lambda\in\R^n}
 \left\{\sum_i p_i\lambda_i+P_{s_{1n}}J_{1n}(0)\right\}.\label{eq:finiteprice}
\end{align}
An optimal model with maturity law $\nu$ can be obtained by splitting only at ties of the two continuations for a minimizing $\lambda$.
\end{theorem}
\begin{proof}
For any model in $\PP_G$, start at $[1,n]$. On the event of reaching $[i,j]$, retain $[i,j-1]$ if $P(R=r_j\mid\FF_{s_{ij}})=0$ and $[i+1,j]$ otherwise. In the second case~\eqref{eq:exclusive} excludes $r_i$. By induction the retained interval contains the realized date almost surely and the decision is measurable at $s_{ij}$. The laws of $W_{s_{ij}}$ restricted to the two events give the split, and independence of subsequent increments gives the two convolutions. Each path reaches one leaf.

Conversely, reach $c_{1n}$ at $s_{1n}$ at constant speed, possible since $\alpha s_{1n}\le c_{1n}\le\beta s_{1n}$. Omit this step when $s_{1n}=0$. At $[i,j]$ choose the left child with probability $(dm^L_{ij}/dm_{ij})(W_{s_{ij}})$ using a fresh independent uniform variable, and the right child otherwise. Run the clock at speed $\alpha$ or $\beta$, respectively, until the child time. Indeed
\[
 c_{i,j-1}-c_{ij}=\alpha(s_{i,j-1}-s_{ij}),\qquad
 c_{i+1,j}-c_{ij}=\beta(s_{i+1,j}-s_{ij}).
\]
The clock therefore ends at the prescribed leaf, with the required distribution by induction.

For any split, integrate the two continuations against the corresponding outgoing measures. When we sum over the nodes, the contributions at all interior nodes cancel. Hence
\begin{align*}
 &P_{s_{1n}}J_{1n}(0)-\sum_i\int(h_i-\lambda_i)\,dm_{ii}\\
 &\qquad=\sum_{i<j}\sum_{a\in\{L,R\}}\int(J_{ij}-J^a_{ij})\,dm^a_{ij}\ge0 .
\end{align*}
Choosing a maximizing child at every node gives equality, proving~\eqref{eq:penalized}. The choice is Borel by continuity of the two continuations.

For the prescribed masses, the indicators of $\{R=r_i\}$ are continuous on $\Omega_G$. Interchanging the infimum in $\lambda$ with the maximum over $\PP_G$ as in~\eqref{eq:minimax} imposes the masses $p_i$ and gives~\eqref{eq:finiteprice} with an infimum. Adding a constant to all $\lambda_i$ leaves the objective unchanged. Normalize $\min_i\lambda_i=0$. The deterministic clock giving a date with zero penalty bounds the first maximum below by $-\|h\|_\infty$. Since $\sum_i p_i\lambda_i\ge(\min_i p_i)\max_i\lambda_i$, the continuous objective has compact sublevel sets in this normalization. Hence the infimum is attained.
With masses $p_i$ and an optimal model, the displayed sum vanishes at a minimizing $\lambda$. Thus, almost everywhere for the incoming measure, both branches can receive positive conditional mass only at a tie.
\end{proof}

For instance, take two dates $r_1<r_2$, let $p=P(R=r_2)$ and $s=s_{12}$. The possible laws on the later branch are exactly
\begin{equation}\label{eq:conv}
 P(W_B\in dx,R=r_2)=((a\,\gamma_s)*\gamma_{B-s})(dx),
 \quad 0\le a\le1,\quad \int a\,d\gamma_s=p .
\end{equation}
Here $a$ is the Radon--Nikodym derivative of the measure sent to the later date with respect to $\gamma_s$. For $g=P_{B-s}(h_2-h_1)$ the additional value over always paying $h_1$ is
\begin{equation}\label{eq:tail}
 \sup_a\int ag\,d\gamma_s
 =\inf_{z\in\R}\left\{pz+\int(g-z)^+\,d\gamma_s\right\}.
\end{equation}
Indeed $a(g-z)\le(g-z)^+$. Choose $z$ with $\gamma_s(g>z)\le p\le\gamma_s(g\ge z)$, set $a=1$ above $z$ and $a=0$ below it, and choose a constant fraction on the level set to give mass $p$. For $p=0,1$ use the constant allocation. When $s=0$, the maturity is independent of $W_B$.

\subsection{Approximation of a prescribed law}

Rounding $R$ directly can require a decision before the rounded date is known. We use Theorem~\ref{thm:reach} to compensate for the change in the decision times. Let $\W(\nu,\mu)$ be the infimum of $\|R-R'\|_{L^\infty}$ over all couplings of the two laws. It is attained by compactness of the couplings on $I^2$ and closedness of each displacement constraint.

\begin{proposition}\label{thm:stability}
If $|h(r,x)-h(r',x')|\le L_t|r-r'|+L_x|x-x'|$ and $h$ is bounded, then for $\delta=\W(\nu,\mu)$,
\begin{equation}\label{eq:stable}
 |V_\nu(h)-V_\mu(h)|\le L_t\delta+
 L_x\sqrt{2d\min\{B,2\delta/\ell\}}.
\end{equation}
The exponent $1/2$ cannot be increased even for a smooth bounded coupon in one dimension.
\end{proposition}
\begin{proof}
Take a model with maturity law $\nu$, set $a=\min(B,2\delta/\ell)$ and assume $a>0$. Sample $R'$ given $R$ from an optimal coupling using an independent uniform random variable $U$. With a further independent Brownian motion $\widetilde W$ define
\[
 W'_u=W_{(u+a)\wedge B}-W_a+\widetilde W_{(u+a-B)^+},
 \quad 0\le u\le B.
\]
Use the filtration generated at $u$ by $\FF_{(u+a)\wedge B}$, $U$ and $\widetilde W$ through $(u+a-B)^+$, with usual augmentation. Independence of the two increment processes shows that $W'$ is Brownian in this filtration. For $u<B-a$, $R'$ lies in the observable interval
\[
 [C_{a+u}+\alpha(B-a-u)-\delta,\ C_{a+u}+\beta(B-a-u)+\delta]
\]
of length $\ell(B-u)$. From $B-a$ onwards $R'$ is known. Thus Theorem~\ref{thm:reach} gives an adapted $C'$ with $C'_B=R'$. Since $\E|W'_B-W_B|^2=\E|\widetilde W_a-W_a|^2=2da$, applying Cauchy--Schwarz and then reversing $\nu,\mu$ proves~\eqref{eq:stable}.

For sharpness put $D=\ell B$ and take equal masses at $\alpha B+\delta,\beta B-\delta$, with $0\le\delta<D/2$. Denote this law by $\nu_\delta$. Its distance to $\nu_0$ is $\delta$. For $h(r,x)=r\Phi(x/\sqrt B)$, where $\Phi$ is the standard normal distribution function, the conditional payoff difference is increasing. By~\eqref{eq:tail} the later date is assigned to $W_s\ge0$ for $\delta>0$, $s=2\delta/\ell$. With $Z$ independent standard normal, the two variables $W_s$ and $W_B-\sqrt B Z$ have correlation $\sqrt{s/(2B)}$. The probability that both are nonnegative equals $1/4+\arcsin(\sqrt{s/(2B)})/(2\pi)$, by the angle of the intersection of the two half-planes in standard bivariate normal coordinates. Subtracting the value at independent dates gives
\[
 V_{\nu_\delta}(h)-V_{\nu_0}(h)
 =\frac{D-2\delta}{2\pi}\arcsin\sqrt{\delta/D}
 \sim\frac{\sqrt D}{2\pi}\sqrt\delta.
\]
\end{proof}

On a grid of maximal spacing $\Delta$ containing both endpoints of $I$, rounding to the nearest date displaces $R$ by at most $\Delta/2$. Thus~\eqref{eq:stable} bounds the pricing error by $L_t\Delta/2+L_x\sqrt{2d\Delta/\ell}$.

\subsection{Settlement at or after the latest maturity}\label{sec:aftertimer}

Suppose $\max G\le T_1$. Conditional on $R=r$, put $T_0=r$, $z_0=B$ and
\begin{equation}\label{eq:tailpoly}
 D(r)=\{z\in\R^m:\ v_-(T_j-T_{j-1})\le z_j-z_{j-1}
                   \le v_+(T_j-T_{j-1}),\ 1\le j\le m\}.
\end{equation}
Define $\Gamma(r)=\operatorname{conv}\{g(z):z\in D(r)\}$. We call a probability $\nu$ on $G$ compatible if it is the law of $R$ in some calibrated extended model. Put $\mathcal N$ equal to the set of compatible laws.

\begin{theorem}\label{thm:tailcal}
A probability $\nu$ on $G$ belongs to $\mathcal N$ if and only if there is a Borel function $y:G\to\R^p$ such that
\begin{equation}\label{eq:compatible}
 y(r)\in\Gamma(r)\quad(r\in G),\qquad
 \int_G y(r)\,\nu(dr)\in\mathfrak Q .
\end{equation}
For such a $\nu$, every $P\in\PP(\nu)$ has a calibrated extension preserving the joint law of $(W,C)$ up to $B$. If $\mathcal N\ne\varnothing$, then
\begin{equation}\label{eq:decomposition}
 \pi^{\rm cont}(H)=\max_{\nu\in\mathcal N}V_\nu(H).
\end{equation}
Here $V_\nu(H)$ uses the restriction to $\Omega_G$ when $\nu(G)=1$.
\end{theorem}
\begin{proof}
Integrating the variance rate gives~\eqref{eq:tailpoly}. Conversely, given $z\in D(r)$, interpolate $A$ linearly through $(r,B)$ and $(T_j,z_j)$, dropping any coincident knot, and then use rate $v_-$. Invert this path after $r$ to obtain the required continuation. Conditional expectation of the payments given $R$ therefore lies in $\Gamma(R)$ almost surely. A Borel version can be defined on the exceptional dates using the constant rate $v_-$.

For the converse let $K_0$ be a compact box containing the sets $D(r)$ and $l=p+1$. By Carath\'eodory's theorem, for each $y\in\Gamma(r)$ the set
\[
 \left\{(\lambda,z^1,\ldots,z^l)\in\Delta_{l-1}\times K_0^l:
 z^a\in D(r)\ (1\le a\le l),\quad
 \sum_{a=1}^l\lambda_a g(z^a)=y\right\}
\]
is nonempty, where $\Delta_{l-1}=\{\lambda\ge0:\sum_a\lambda_a=1\}$. Its graph in all variables including $(r,y)$ is compact by~\eqref{eq:tailpoly}. For any closed box of parameters the pairs $(r,y)$ whose section meets it form a compact projection. Bisect an enclosing box in each coordinate, select the first closed child meeting the section, and repeat. The nested boxes shrink to a point of the section, and the limit is Borel since each choice is Borel.

Use this selection at $(R,y(R))$. At $B$ choose one of the $l$ continuations with probabilities $\lambda_a$ by a fresh independent uniform variable, interpolate as above and append independent Brownian increments. The conditional mean given the entire history up to $B$ is $y(R)$. Equation~\eqref{eq:compatible} gives calibration without changing that history. Maximizing over the laws up to $B$ and using attainment in~\eqref{eq:dateoptions} proves~\eqref{eq:decomposition}.
\end{proof}

For finite $G=\{r_1<\cdots<r_n\}$ and piecewise affine payoffs with finitely many pieces, cut each $D(r_i)$ at the payoff breakpoints. Let $\mathcal Z_i$ be the union of the vertex sets of the resulting polytopes. With $b=(b_k)_k$ and $a=(a_k)_k$, the possible masses $p_i$ are specified by
\begin{equation}\label{eq:massLP}
 \begin{gathered}
 x_{iz}\ge0,\qquad \sum_{z\in\mathcal Z_i}x_{iz}=p_i,\qquad \sum_i p_i=1,\\
 b\le\sum_i\sum_{z\in\mathcal Z_i} x_{iz}g(z)\le a .
 \end{gathered}
\end{equation}
Indeed the image of a polytope under an affine map is the convex hull of the images of its vertices. The variables $x_{iz}$ are the joint masses of the date and variance knots. For a coupon $h(R,W_B)$ there is also a direct formula. Since $L_\theta(c)$ depends only on $r=c(B)$, Theorems~\ref{thm:rec} and~\ref{thm:calendar} give
\begin{equation}\label{eq:afterdual}
 \pi^{\rm cont}(h)=\inf_{\theta\in\R^p}\{q(\theta)+P_{s_{1n}}J_{1n}^{\theta}(0)\},
 \quad J^\theta_{ii}(w)=h_i(w)-\min_{z\in D(r_i)}\theta\cdot g(z),
\end{equation}
with internal nodes given by~\eqref{eq:rec}. This formula uses continuous payoffs and does not require piecewise affinity.

If $T_1<\max G$, preserving the entire history may be impossible. For $r\in G$ in the interior of $I$ with $T_1<r$, increase the constant variance rate $B/r$ by $\varepsilon$ on $[0,T_1]$ and decrease it by $\varepsilon T_1/(r-T_1)$ on $(T_1,r]$. Both clocks are admissible for small $\varepsilon>0$ and end at $r$, but only the original one satisfies $\E A_{T_1}=BT_1/r$.

For a duration payoff $f(R)$ and $G=I$, suppose that calibration is feasible and that $f$ and the components of $g$ are piecewise affine with finitely many pieces. We can then use a finite linear program. Partition $I$ at the settlement dates and insert $(r,B)$ in chronological order among $(0,0),(T_j,z_j)$ in each subinterval. Require consecutive knots to satisfy
\begin{equation}\label{eq:knots}
 v_-(t'-t)\le z'-z\le v_+(t'-t).
\end{equation}
Subdivide the resulting polytopes wherever $f$ or $g$ changes slope. Maximize or minimize expected $f$ over probability weights on the vertices subject to the quote box. Indeed, on each cell $(f,g)$ is affine, hence each point is equivalent in payoffs to a mixture of vertices. Conversely choose a vertex independently of $W$ and interpolate the calendar variance through its knots, continuing at an admissible rate. Coincident times have equal readings by~\eqref{eq:knots}. Theorem~\ref{thm:calendar} now gives both hedging prices. Section~\ref{sec:replay} applies this calculation before imposing any date restriction.

\section{Options on sampled variance}\label{sec:discrete}

We now use the first stock, written $S$, to define the sampled contracts. Assume throughout this section that $\max G<T_1$. The common deterministic grid $0=t_0<\cdots<t_{n_f}=T_m$ contains every $T_j$. Contract $k$ uses all fixings through $T_{j(k)}$. Set
\[
 \widehat A_t=\sum_{i:\,t_i\le t}(\log S_{t_i}-\log S_{t_{i-1}})^2,\qquad
 Y=\widehat A_R,\qquad \widehat F_k=g_k(\widehat A_{T_{j(k)}}).
\]
In particular a fixing at $R$ is included in $Y$. Each $g_k$ is continuous and piecewise affine on $[0,\infty)$ with finitely many pieces. Let $\sigma_k$ be its slope on the last piece and $L=\max_k\operatorname{Lip}(g_k)$. Define $\pi^{\rm samp}$ by~\eqref{eq:cashledger} with $\widehat F$ in place of $F$. The account permits borrowing even when an individual sampled payment is unbounded. No further stock trade is possible after $R$.

\subsection{Guaranteed receipts at maturity}

Unlike continuous variance, the remaining sum of squares need not be bounded away from zero. Nor is there any finite upper bound. For $y\ge0$ put
\begin{align}
 l_\theta(y)&=\inf_{x\in[0,\infty)^m}
 \sum_{k=1}^p\theta_k g_k\left(y+\sum_{j=1}^{j(k)}x_j\right),\label{eq:discretereserve}\\
 \Theta&=\left\{\theta\in\R^p:
 \sum_{k:\,j(k)\ge j}\theta_k\sigma_k\ge0,\quad 1\le j\le m\right\}.\label{eq:cone}
\end{align}
Here $x_1$ sums the squares of returns completed in $(R,T_1]$, and $x_j$ does the same over $(T_{j-1},T_j]$ for $j>1$. A short straddle by itself has unbounded liability. In a portfolio the other positions may offset this liability, as expressed by the inequalities in~\eqref{eq:cone}.

\begin{theorem}\label{thm:sampleddual}
(i) A finite-capital hedge of a bounded Borel claim $H$ with position $\theta$ is possible only if $\theta\in\Theta$. For such a position the sampled hedge inequality is equivalent to
\begin{equation}\label{eq:residual}
 x-q(\theta)+(\phi\cdot X)_B\ge H-l_\theta(Y)\qquad\PP_G\text{-q.s.}
\end{equation}
The function $l_\theta$ is bounded below on $[0,\infty)$ and satisfies
\begin{equation}\label{eq:reservelip}
 |l_\theta(y)-l_\theta(y')|\le L\|\theta\|_1|y-y'|.
\end{equation}

\noindent (ii) Let $G$ be finite and $H$ bounded and continuous on $\Omega_G$. Suppose a sampled calibrated law exists. Define
\[
 \mathcal D_G=\{P\in\PP_G:\E_P l_\theta(Y)\le q(\theta)
                         \text{ for all }\theta\in\Theta\}.
\]
Then $\mathcal D_G$ is nonempty and compact, and
\begin{align}
 \pi^{\rm samp}(H)
 &=\inf_{\theta\in\Theta}
 \{q(\theta)+\max_{P\in\PP_G}\E_P[H-l_\theta(Y)]\}\notag\\
 &=\max_{P\in\mathcal D_G}\E_P H.\label{eq:sampledgeneraldual}
\end{align}
For a single sampled straddle with strike $k\ge0$, bid $b$ and ask $a$, the sole constraint on $\PP_G$ is $\E_P(Y-k)^+\le a$.
\end{theorem}
\begin{proof}
\noindent (i) Write $g_k(z)=\sigma_k z+b'_k(z)$ with $b'_k$ bounded. In~\eqref{eq:discretereserve} the coefficient of $x_j$ is exactly the sum in~\eqref{eq:cone}. The coefficient of $y$ is the sum for $j=1$. If one sum is negative the infimum is $-\infty$. Otherwise the linear terms are nonnegative and taking $x=0$ gives an upper bound of order $1+y$. Comparing the same $x$ at two starting values and taking infima gives~\eqref{eq:reservelip}.

Fix any law up to $B$ and append independent Brownian increments with constant calendar variance rate $v_-$. Given the past through $B$, the remaining log increments from $R$ to the first future fixing and between future fixings are independent Gaussian variables with strictly positive variances. The first return also includes the known change from the last completed fixing to $R$. Translation by this amount leaves full support on the Euclidean space of returns. Every block contains at least one future fixing. The map from returns to their block sums of squares is continuous and onto $[0,\infty)^m$, since one return in each block can equal the square root of its prescribed sum and all others can vanish. Thus each relative open neighbourhood of a possible vector of sums has positive conditional probability.

If the wealth falls strictly below the right side of~\eqref{eq:residual} on a set of positive probability, continuity of the payoffs gives a positive conditional probability of final shortfall there. This also excludes $l_\theta=-\infty$. Conversely, the realized block sums are nonnegative under every extension, so~\eqref{eq:residual} suffices.

\noindent (ii) On a convergent sequence in $\Omega_G$, the date is eventually fixed. The inverse clocks then converge at each completed fixing, so $Y$ is continuous. Moreover $Y\le c(1+\sup_{u\le B}|W_u|^2)$ for a grid-dependent constant $c$. The common Wiener marginal gives uniform integrability. Hence $\E_P l_\theta(Y)$ is continuous in $P$ by truncation and~\eqref{eq:reservelip}. The residual $H-l_\theta(Y)$ is continuous and bounded above. Lemma~\ref{lem:lag} and part (i) give the first equality.

For each $y$, $l_\theta(y)$ is concave, positively homogeneous and upper semicontinuous in $\theta$ as an infimum of linear functions. For bounded $\theta\in\Theta$, the proof of part (i) gives a common constant lower bound and a common upper bound $c'(1+y)$. The reverse Fatou lemma gives upper semicontinuity of $\E_P l_\theta(Y)$ in $\theta$. Sion's theorem therefore interchanges the extrema. Scaling $\theta$ shows that the inner infimum of $q(\theta)-\E_P l_\theta(Y)$ is zero on $\mathcal D_G$ and $-\infty$ outside. Each defining inequality is closed. The restriction of a sampled calibrated model belongs to $\mathcal D_G$ since $l_\theta(Y)\le\theta\cdot\widehat F$ and $\theta\cdot\E\widehat F\le q(\theta)$. This proves attainment. For $g(z)=|z-k|$, the cone requires $\theta\ge0$ and minimizing over $z\ge y$ gives $l_\theta(y)=\theta(y-k)^+$. Thus only the ask enters the constraint.
\end{proof}

\subsection{The limit of fine monitoring}\label{sec:portfoliolimit}
If maturities increase to a fixing date, $Y$ can jump at the limit. For general compact $G$ we use~\eqref{eq:residual} directly, estimating the sampling error at each settlement and at the last fixing up to expiry. Let $d_i=t_i-t_{i-1}$ and $\delta=\max_i d_i$. In calendar time $\log(S_t/S_0)=N_t-A_t/2$ with $N_t=W^1_{A_t}$ and $\langle N\rangle=A$ on $[0,T_m]$.
\begin{lemma}\label{prop:monitor}
For a fixing date $T$ define
\begin{align*}
 e_1(T)&=v_+^{3/2}\sum_{t_i\le T}d_i^{3/2}
            +\tfrac14v_+^2\sum_{t_i\le T}d_i^2,\\
 e_2(T)&=e_1(T)+\sqrt{2}\,v_+\left(\sum_{t_i\le T}d_i^2\right)^{1/2}.
\end{align*}
Uniformly over $\mathcal M_G$,
\[
 |\E(\widehat A_T-A_T)|\le e_1(T),\qquad
 \E|\widehat A_T-A_T|\le e_2(T).
\]
Moreover
\begin{equation}\label{eq:stoppederror}
 \sup_{P\in\PP_G}\E_P|Y-B|\le
 d_*:=e_1(T_m)+2\sqrt2\,v_+\left(\sum_{i=1}^{n_f} d_i^2\right)^{1/2}+v_+\delta .
\end{equation}
\end{lemma}
\begin{proof}
Let $\Delta_i$ denote an increment over $(t_{i-1},t_i]$. The martingale part of the error in the sum is
\[
 M_j=\sum_{i=1}^j[(\Delta_iN)^2-\Delta_i A]
 =2\sum_{i=1}^j\int_{t_{i-1}}^{t_i}(N_s-N_{t_{i-1}})\,dN_s .
\]
It\^o isometry gives
$\E M_j^2\le4v_+^2\sum_{i=1}^j\int_{t_{i-1}}^{t_i}(s-t_{i-1})\,ds
 =2v_+^2\sum_{i=1}^j d_i^2$.
The other terms are $-\Delta_iN\Delta_i A+(\Delta_i A)^2/4$. The expected sum of their absolute values through $T$ is at most $e_1(T)$ since $\Delta_i A\le v_+d_i$ and $\E|\Delta_iN|\le\sqrt{v_+d_i}$. This gives both deterministic estimates.

Extend any law in $\PP_G$ at a constant rate. The last completed fixing before or at $R$ misses at most $v_+\delta$ of the budget. The index of this fixing need not be a stopping time. Bound its martingale error by $\max_j|M_j|$ and use Doob's inequality $\E\max_j|M_j|\le2(\E M_{n_f}^2)^{1/2}$. This gives~\eqref{eq:stoppederror}.
\end{proof}

Let the grids have mesh $\delta_n\to0$, and use subscripts $n$ for sampled quantities, including $d_n=d_*$ from~\eqref{eq:stoppederror}. The quote boxes are $\mathfrak Q_n$ for sampled contracts and $\mathfrak Q$ for continuous variance, with costs $q_n,q$. Set
\begin{align*}
 \tau_n&=\max_k\max\{|b_{k,n}-b_k|,|a_{k,n}-a_k|\},\qquad
 \epsilon_n=L\max_j e_{2,n}(T_j),\\
 \mathcal A&=\{\E_P F:P\in\mathcal M_G\},\qquad
 \mathcal A_n=\{\E_P\widehat F^{(n)}:P\in\mathcal M_G\}.
\end{align*}
The sets of expectations are compact and convex. For $\mathcal A_n$ this follows from continuity at the fixed observation times and a bound by a grid-dependent multiple of $1+\sup_{u\le\bar B}|W_u|^2$. Write $V(H)=\pi^{\rm cont}(H)$, $V_0(H)=\pi_G^0(H)$ and
\[
 V_n(H)=\sup\{\E_P H:P\in\mathcal M_G,\ \E_P\widehat F^{(n)}\in\mathfrak Q_n\}.
\]
For sets $K,D\subset\R^p$ use $K-D=\{x-y:x\in K,y\in D\}$. Our assumption concerns the possible differences between a quote and a model expectation.

\begin{theorem}\label{thm:portfoliolimit}
Suppose $\tau_n\to0$ and for some $\rho>0$,
\begin{equation}\label{eq:quotecube}
 [-\rho,\rho]^p\subset\mathfrak Q-\mathcal A .
\end{equation}
For every bounded continuous claim $H$ on $\Omega_G$ the following statements hold.

\noindent (i) If $\eta_n:=\epsilon_n+\tau_n<\rho$, the sampled market admits a calibrated law and
\begin{equation}\label{eq:portfolioexpectation}
 |V_n(H)-V(H)|\le 2\|H\|_\infty\,\eta_n/\rho .
\end{equation}

\noindent (ii) If $Ld_n+\tau_n\le\rho$, then
\begin{equation}\label{eq:portfoliostockonly}
 \pi_n^{\rm samp}(H)=V_0(H).
\end{equation}
Both bounds hold for all sufficiently large $n$, independently of $H$. In particular,
\begin{equation}\label{eq:portfoliogap}
 \lim_n\{\pi_n^{\rm samp}(H)-V_n(H)\}
 =\max_{\nu\in\mathcal P(G)} V_\nu(H)-\max_{\nu\in\mathcal N}V_\nu(H),
\end{equation}
where $\mathcal P(G)$ denotes all probability measures on $G$.

\noindent (iii) The limit in~\eqref{eq:portfoliogap} is zero for every such $H$ if and only if
\begin{equation}\label{eq:pure}
 \Gamma(r)\cap\mathfrak Q\ne\varnothing\qquad(r\in G).
\end{equation}
\end{theorem}
\begin{proof}
Put $K=\mathfrak Q-\mathcal A$ and $K_n=\mathfrak Q_n-\mathcal A_n$. By Lemma~\ref{prop:monitor}, for the same law $P$,
\[
 \|\E_P\widehat F^{(n)}-\E_P F\|_\infty\le\epsilon_n.
\]
Projecting a quote coordinatewise onto the other box changes it by at most $\tau_n$. Thus every point of $K$ is within $\eta_n$ in the sup norm of a point of $K_n$ and conversely. For each $\theta$,
\[
 \max_{z\in K_n}\theta\cdot z\ge
 \max_{z\in K}\theta\cdot z-\eta_n\|\theta\|_1
 \ge(\rho-\eta_n)\|\theta\|_1.
\]
Compact convex separation yields $[-(\rho-\eta_n),\rho-\eta_n]^p\subset K_n$ if $\eta_n<\rho$. In particular $0\in K_n$, which proves feasibility.

Take a continuously calibrated $P$ and clip $\E_P F$ to the sampled box, obtaining $y\in\mathfrak Q_n$. Then $z=y-\E_P\widehat F^{(n)}$ has norm at most $\eta_n$. For $0<\eta_n<\rho$ set $\lambda=\eta_n/\rho$. Since $(1-\lambda)\eta_n/\lambda=\rho-\eta_n$, there are $y'\in\mathfrak Q_n$ and $P'\in\mathcal M_G$ with
\[
 y'-\E_{P'}\widehat F^{(n)}=-(1-\lambda)z/\lambda.
\]
The mixture $(1-\lambda)P+\lambda P'$ has sampled expectation $(1-\lambda)y+\lambda y'\in\mathfrak Q_n$. Its expected claim differs by at most $2\lambda\|H\|_\infty$. Starting from a sampled calibrated law and using the cube of radius $\rho$ in $K$ gives the converse bound with the same $\lambda$. For $\eta_n=0$ the constraints agree. This proves (i).

For (ii) take $\theta\in\Theta$. Every continuous variance path satisfies $B\le A_{T_1}\le\cdots\le A_{T_m}$. Using its successive increments in~\eqref{eq:discretereserve} yields $l_\theta(B)\le\min_{z\in\mathcal A}\theta\cdot z$. In consequence,
\begin{align*}
 q_n(\theta)-l_\theta(B)
 &\ge q(\theta)-\min_{z\in\mathcal A}\theta\cdot z-\tau_n\|\theta\|_1\\
 &=\max_{z\in K}\theta\cdot z-\tau_n\|\theta\|_1
 \ge(\rho-\tau_n)\|\theta\|_1 .
\end{align*}
By~\eqref{eq:reservelip} and~\eqref{eq:stoppederror},
\begin{equation}\label{eq:portfoliomargin}
 q_n(\theta)-\E_P l_\theta(Y_n)
 \ge(\rho-\tau_n-Ld_n)\|\theta\|_1,\qquad P\in\PP_G.
\end{equation}
Taking expectations in~\eqref{eq:residual} now gives $x\ge\E_P H$ for every $P\in\PP_G$. The opposite bound follows by taking $\theta=0$ in Lemma~\ref{lem:lag}. Finally every law on $G$ is attainable before calibration. Equations~\eqref{eq:stockmax} and~\eqref{eq:decomposition} give~\eqref{eq:portfoliogap}.

To prove (iii), suppose first that~\eqref{eq:pure} holds. Then every point mass on $G$ is compatible by Theorem~\ref{thm:tailcal}. The compatible laws form a compact convex set as the continuous image under $P\mapsto\Law_P(R)$ of the compact convex calibrated set. Finite mixtures of point masses are dense, so all laws are compatible. Conversely if~\eqref{eq:pure} fails at $r_0$, the stock-only upper price of $-|R-r_0|$ is zero, but its calibrated maximum is strictly negative since it is attained and $\delta_{r_0}$ is incompatible.
\end{proof}
Condition~\eqref{eq:quotecube} holds if $z_*+[-\rho,\rho]^p\subset\mathcal A$ for some $z_*\in\mathfrak Q$. This includes point quotes. It also holds if a model expectation lies at distance at least $\rho$ from each face of $\mathfrak Q$, even when $\mathcal A$ has empty interior. For~\eqref{eq:portfoliostockonly} alone the proof needs only
$q(\theta)-l_\theta(B)\ge\rho\|\theta\|_1$ on $\Theta$. For a single straddle the same estimate, with $q_n(\theta)=a_n\theta$ for $\theta\ge0$, shows that it suffices to have $\liminf_n a_n>(B-k)^+$. When $k\le B$ and the sampled markets are feasible, this follows from
\[
 a_n\ge B-k+v_-(T_1-\max G)-e_{2,n}(T_1).
\]

\subsection{The size of the hedging gap}\label{ex:settlementgap}

\emph{Two maturities.} Let $G=\{\alpha B,\beta B\}=\{r_1,r_2\}$ and $H=\one_{\{R=r_1\}}$. For a straddle at $T>r_2$ with $0<k\le B$, the minimum continuous payoff at $r_i$ is $L_i=B-k+v_-(T-r_i)$. Put $\Delta L=L_1-L_2$ and quote both the continuous and sampled contracts at the same interval $[q-\eta,q+\eta]$, where $q=(L_1+L_2)/2$ and $0\le\eta<q$. The attainable expectations contain $[L_2,L_1]$ by mixing branches with continuation rate $v_-$, so~\eqref{eq:quotecube} holds with $\rho=\Delta L/2$. Since the continuous payoff dominates $L_2+\Delta L H$, a position of $1/\Delta L$ straddles financed in part by borrowing $L_2/\Delta L$ covers $H$. Cash alone costs one. Assigning probability $\min\{1,1/2+\eta/\Delta L\}$ to early expiry and using rate $v_-$ thereafter attains the smaller cost in expectation. Hence Theorem~\ref{thm:portfoliolimit} gives
\[
 \lim_n V_n(H)=\pi^{\rm cont}(H)=\min\{1,1/2+\eta/\Delta L\},
 \qquad \pi_n^{\rm samp}(H)=1,
\]
where the last equality holds on every sufficiently fine grid. With $B=.04$, $v_-=.04$, $v_+=.16$, $T=2$ and $k=.03$, a half-spread of $.003$ leaves a gap of $.40$ per unit payment.

\emph{All maturities.} The gap persists when all dates in $I$ are allowed. Consider one stock and a single variance swap settling at $T>\beta B$. Equivalently, trade the payment $A_T$ in both directions at the price
\begin{equation}\label{eq:swap}
 z_0=B+v_+(T-m_0),\qquad m_0=(\alpha+\beta)B/2.
\end{equation}
Write $D=\ell B$. Since $A_T\le B+v_+(T-R)$, calibration implies $\E R\le m_0$. Every model up to $B$ with $\E R=m_0$ can be calibrated by using rate $v_+$ thereafter. The possible values of $\E A_T$ fill $[v_-T,v_+T]$ by constant rates. The price $z_0$ lies strictly between these endpoints since $v_-T<B+v_-(T-m_0)<z_0$ and $z_0<v_+T$, so~\eqref{eq:quotecube} holds for a point quote.

\begin{proposition}\label{thm:arcsine}
Take $H=R\one_{\{W_B\ge0\}}$ and use the same price $z_0$ for sampled variance. Then
\[
 \pi^{\rm cont}(H)=\lim_n V_n(H)=\frac{m_0}{2}+\frac D8,\qquad
 \pi_n^{\rm samp}(H)=\frac{\beta B}{2}\quad\text{for all large }n .
\]
The unique maximizing maturity law for continuous calibration is the arcsine law $\nu_*$ on $I$ with density $1/(\pi\sqrt{(r-\alpha B)(\beta B-r)})$ in its interior. For every compatible law $\nu$,
\begin{equation}\label{eq:arcprices}
 \pi^{\rm cont}(H)-V_\nu(H)\ge\frac{W_1(\nu,\nu_*)^2}{16D},
\end{equation}
where $W_1$ is the infimum of $\E|R-R'|$ over couplings. Here $V_\nu$ denotes the maximum of the expected digital coupon over $\PP(\nu)$.
\end{proposition}
\begin{proof}
Bound the indicator above and below by continuous ramps agreeing with it off $[-\varepsilon,\varepsilon]$. The expected coupons differ by at most $\beta B\,P(|W_B|\le\varepsilon)$ uniformly in the model since $W_B\sim N(0,B)$. Hence expectations are continuous in the law and attain their maxima. By monotonicity the pricing formulas extend to $H$ as $\varepsilon\downarrow0$, since the grid bound in Theorem~\ref{thm:portfoliolimit}\,(ii) is independent of the ramps. The clock $C_u=\beta u$ attains the stock-only bound $\beta B/2$.

Let $a_u=(\dot C_u-\alpha)/\ell$ almost everywhere. A predictable version is obtained by taking the limit superior of $[n(C_u-C_{(u-1/n)^+})-\alpha]/\ell$ clipped to $[0,1]$, since the difference quotients are continuous and adapted and converge almost everywhere on each Lipschitz path. For $u<B$ put $M_u=\Phi(W_u/\sqrt{B-u})=P(W_B\ge0\mid\FF_u)$. Conditioning and integrating yields
\[
 \E H=\tfrac12\E R+\ell\int_0^B \E[a_u(M_u-\tfrac12)]\,du .
\]
Each integrand is maximized by $a_u^*=\one_{\{W_u>0\}}$. The clock with this speed has $\E R^*=m_0$, so its extension at rate $v_+$ attains the bound. Its maturity $R^*=\alpha B+\ell\int_0^B a_u^*\,du$ has law $\nu_*$ by L\'evy's occupation time formula~\citep[Theorem~5.28]{MP}. The Gaussian quadrant computation in Proposition~\ref{thm:stability} gives
\[
 \ell\int_0^B\E[a_u^*(M_u-\tfrac12)]\,du
 =\frac{\ell}{2\pi}\int_0^B\arcsin\sqrt{u/B}\,du
 =\frac D8,
\]
where the last equality follows by substituting $u=B\sin^2 t$.

To quantify the loss, take $U$ uniform on $(0,B)$ independently of the market. Set $Z=|M_U-1/2|$, $H_0=|a_U-a^*_U|$ and $q_0=\E H_0$. Since $\E R\le m_0$, the loss is at least $D\E[H_0 Z]$. For $0<y\le1/4$, conditioning on $U/B=v$ gives
\[
 P(Z\le y\mid U/B=v)
 \le\sqrt{2/\pi}\sqrt{(1-v)/v}\,\Phi^{-1}(1/2+y).
\]
The final factor is at most $y/\varphi(1)$, where $\varphi$ is the standard normal density, since $\Phi(1)>3/4$. The integral of $\sqrt{(1-v)/v}$ on $(0,1)$ is $\pi/2$. Hence $P(Z\le y)\le8y$ for all $y>0$, using the trivial bound for larger $y$. As $0\le H_0\le1$,
\[
 \E[H_0Z]=\int_0^\infty\E[H_0\one_{\{Z>y\}}]\,dy
 \ge\int_0^{q_0/8}(q_0-8y)\,dy=q_0^2/16.
\]
The same Brownian motion couples $R$ and $R^*$ with $\E|R-R^*|\le Dq_0$. Taking the maximum at fixed $\nu$ proves~\eqref{eq:arcprices}, and uniqueness follows.
\end{proof}

The difference between the sampled and continuous hedging prices in this example is $D/8$. Thus the loss of hedging value occurs for an entire interval of possible maturities even when the only static instrument is a swap.

\section{Evidence from SPX variance quotes}\label{sec:replay}

\subsection{Market inputs and bounds on mean maturity}

We use the three at-the-money SPX variance straddles reported by \citet[Section~4]{CGMY}. We treat the reported tenors as exact inputs. We calibrate separately on the two dates in Table~\ref{tab:historical}. For a tenor $T_j$ and a swap reference level $k_j$ in volatility points, the normalized underlying and straddle prices are
\[
 \kappa_j=T_j(k_j/100)^2,\qquad Z_j=A_{T_j}/\kappa_j,\qquad
 b_j=2\,\mathrm{bid}_j/k_j,\quad a_j=2\,\mathrm{ask}_j/k_j .
\]
Table~\ref{tab:historical} gives bids and asks in volatility points followed by their normalized values. We trade $Z_j$ and $|Z_j-1|$. The constraint $\E Z_j=1$ assumes two-way swap trading at the reference level. We relax it below. We hold quotes fixed across monitoring conventions and specify the timer terms and fixing schedules for the experiment.

\begin{table}[!htb]\centering
\normalsize\setlength{\tabcolsep}{2pt}\renewcommand{\arraystretch}{1.02}
\caption{SPX variance straddle quotes}\label{tab:historical}\par\smallskip
\begin{tabular*}{\linewidth}{@{\extracolsep{\fill}}llrrrrr@{}}\toprule
Quote date & Expiry & $T_j$ & $k_j$ & Bid/ask & $b_j$ & $a_j$\\\midrule
15 Jan 2009 & Jun 2009 & .4247 & 48.5 & 16.25/18.25 & .67010 & .75258\\
4 Feb 2009 & Dec 2009 & .8685 & 41.5 & 14.70/16.00 & .70843 & .77108\\
4 Feb 2009 & Dec 2010 & 1.8675 & 39.5 & 13.85/15.50 & .70127 & .78481\\\bottomrule
\end{tabular*}
\end{table}

Set $B=.07$ and $[v_-,v_+]=[.04,.49]$, corresponding to annual volatilities between $20\%$ and $70\%$. Allowing the full interval $I=[1/7,1.75]$ years, we first price $R$ under continuous monitoring. The earliest variance settlement may precede the timer, so we use~\eqref{eq:knots}. We enumerate the vertices obtained by ordering $R$ among the settlement dates and cutting at $A_{T_j}=\kappa_j$. Table~\ref{tab:duration} gives the resulting bounds on mean maturity in years.
\begin{table}[!htb]\centering
\normalsize\setlength{\tabcolsep}{2pt}\renewcommand{\arraystretch}{1.02}
\caption{Bounds on mean maturity}\label{tab:duration}\par\smallskip
\begin{tabular*}{\linewidth}{@{\extracolsep{\fill}}lrrrr@{}}\toprule
 &\multicolumn{2}{c}{15 January 2009}&\multicolumn{2}{c}{4 February 2009}\\
\cmidrule(lr){2-3}\cmidrule(lr){4-5}
Instruments & Lower & Upper & Lower & Upper\\\midrule
Stock and cash & .14286 & 1.75000 & .14286 & 1.75000\\
Swaps & .14286 & 1.05277 & .14286 & 1.27777\\
Swaps and straddles & .26788 & .91550 & .29343 & 1.11263\\\bottomrule
\end{tabular*}
\end{table}

On both dates the swaps alone leave the lower price unchanged. Adding the straddles excludes a law concentrated at the earliest maturity and increases the lower price by $.12503$ and $.15057$ years, respectively. The two dates have different quoted tenors, so their difference cannot be attributed to a change in the market alone.

\subsection{Which quotes affect the equity coupon?}

For February restrict every model to $G=\{r_1,r_2\}=\{.25,.75\}$. The near and far contracts, expiring in December 2009 and December 2010, both settle after $r_2$. With $K=s_1e^{-B/2}$, the coupon~\eqref{eq:coupon} is $H=R\one_{\{W_B^1\ge0\}}$. The approximation in Proposition~\ref{thm:arcsine} applies to $\pm H$. Write
\[
 F=(Z_1,Z_2,|Z_1-1|,|Z_2-1|),\quad
 \mathfrak Q=\{1\}^2\times[b_1,a_1]\times[b_2,a_2].
\]

Let $p=P(R=r_2)$ and put
\[
 l_i=\frac{B+v_-(T_1-r_i)}{\kappa_1},\quad
 u_i=\frac{B+v_+(T_1-r_i)}{\kappa_1},\quad
 d_0=\frac{b_1}{2},\quad k_*=\frac{u_1-1}{u_1-l_1}.
\]
Since $l_2<l_1<u_2<1<u_1$, the near call $(Z_1-1)^+$ can pay only at the earlier maturity. The near swap and the straddle bid imply $\E(Z_1-1)^+\ge d_0$. On the early branch the call is bounded by both $u_1-1$ and $k_*(Z_1-l_1)$, the latter by convexity. On the late branch it is zero and hence at most $k_*(Z_1-l_2)$. Taking expectations gives
\[
 d_0\le\min\{(1-p)(u_1-1),\ k_*[1-l_1+p(l_1-l_2)]\}.
\]
Consequently
\begin{equation}\label{eq:bidcertificate}
 p_-:=\frac{d_0/k_*-(1-l_1)}{l_1-l_2}
 \ \le p\le\
 p_+:=1-\frac{d_0}{u_1-1}.
\end{equation}

To check attainability with both tenors, use the seven deterministic paths in Table~\ref{tab:paths}, interpolating $A$ through $(0,0),(R,B),(T_1,A_{T_1}),(T_2,A_{T_2})$. Their successive slopes are in $[.04,.49]$. In the table $\kappa_2=.2913766875$. For a path $i$ denote its column by $m_i=(1,F_i^{\mathsf T})^{\mathsf T}$, where $F_i$ is its four-dimensional payment vector. For each ordered list $J$ of five paths let $M_J$ have columns $m_i$, $i\in J$. Use
\[
 J_-=(1,2,3,4,5),\quad J_+=(3,4,5,6,7),\quad J_*=(2,3,4,5,6).
\]
The first two weight vectors are
$w^\pm=M_{J_\pm}^{-1}(1,1,1,b_1,a_2)^{\mathsf T}$.
Table~\ref{tab:paths} rounds weights to six decimals and uses dashes for zero. The third mixture gives both straddle midpoints. Summing the first two sets of weights over the late paths gives
\[
 p_-=\frac{5314066377483}{9535470400000},\qquad
 p_+=\frac{22733966}{29798345}.
\]
These mixtures satisfy the two swap equations and both straddle spreads. All intermediate probabilities follow by mixing. The near swap and straddle therefore give sharp bounds even after the far quotes are imposed.

\begin{table}[!htb]\centering
\normalsize\setlength{\tabcolsep}{2pt}\renewcommand{\arraystretch}{1.02}
\caption{Variance paths and mixing weights}\label{tab:paths}\par\smallskip
\begin{tabular*}{\linewidth}{@{\extracolsep{\fill}}crrrrrr@{}}\toprule
$i$ & $R$ & $A_{T_1}$ & $A_{T_2}$ & $w^-$ & $w^+$ & $w^*$\\\midrule
1 & .25 & .094740 & .134700 & .101334 & -- & --\\
2 & .25 & .094740 & $\kappa_2$ & .104298 & -- & .049268\\
3 & .25 & .373065 & .413025 & .046887 & .103028 & .128654\\
4 & .25 & .373065 & .862575 & .190186 & .134044 & .118901\\
5 & .75 & .074740 & .114700 & .557295 & .593311 & .612712\\
6 & .75 & .074740 & .564250 & -- & .092492 & .090464\\
7 & .75 & .128065 & .168025 & -- & .077124 & --\\\bottomrule
\end{tabular*}
\end{table}

To check~\eqref{eq:quotecube} set $z_*=(1,1,(b_1+a_1)/2,(b_2+a_2)/2)$ and $M=M_{J_*}$. With $w^*=M^{-1}(1,z_*^{\mathsf T})^{\mathsf T}$ the five quantities
\[
 w_i^*-.006\sum_{j=2}^5|(M^{-1})_{ij}|,\qquad i=1,\ldots,5,
\]
exceed $.0043,.0954,.0856,.6028,.0356$, respectively, by direct substitution using the unrounded inputs. Thus the weights remain positive for every perturbation of $z_*$ of sup norm at most $.006$. Their sum stays one by the first row of $M$. Hence $\mathcal A$ contains this entire cube, proving~\eqref{eq:quotecube} with $\rho=.006$ despite the two exact references.
Thus the calibrated expectations under sampled monitoring converge to the continuous prices by Theorem~\ref{thm:portfoliolimit}.

Finally, let $s=B-(r_2-r_1)/\ell$ and let $\varphi$ denote the standard normal density. Given $W_s^1=\sqrt s\,z$, the conditional probability of a positive terminal coordinate is $\Phi(z\sqrt{s/(B-s)})$. This is increasing in $z$. For a fixed late mass $p$,~\eqref{eq:conv}--\eqref{eq:tail} assign the upper tail of $W_s^1$ to the late date for the seller and the lower tail for the buyer. By symmetry their respective values are
\begin{equation}\label{eq:empgauss}
 U_\pm(p)=\frac{r_1}{2}+(r_2-r_1)
 \int_{\Phi^{-1}(1-p)}^\infty
 \Phi\!\left(\pm z\sqrt{s/(B-s)}\right)\varphi(z)\,dz .
\end{equation}
Both functions increase in $p$. By Theorem~\ref{thm:tailcal} each allocation at a compatible $p$ admits a calibrated extension. Evaluating~\eqref{eq:empgauss} at the two endpoints yields
\[
 [U_-(p_-),U_+(p_+)]\simeq[.18763,.36906].
\]

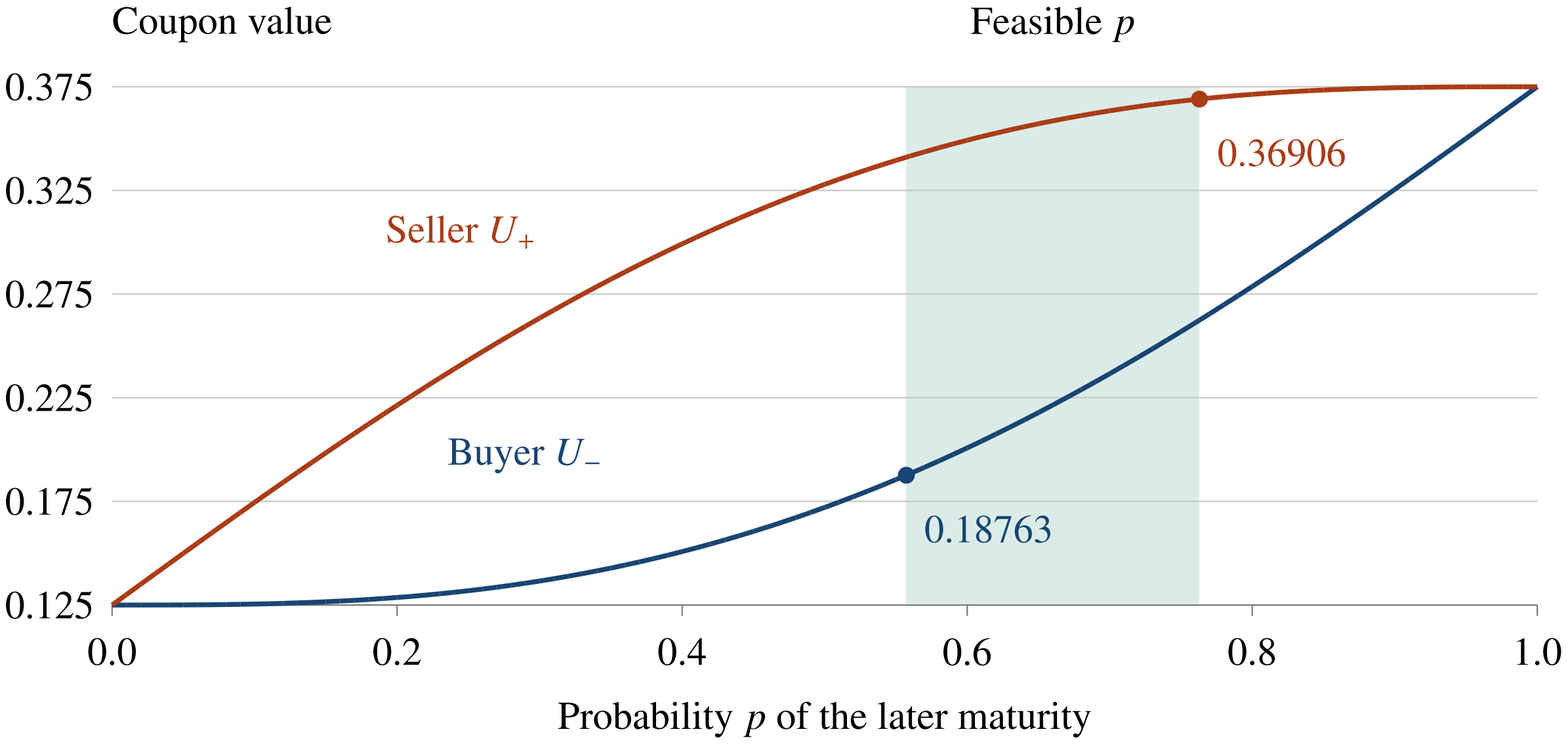
\begin{figure}[!htb]\centering
\begingroup%
\setlength{\unitlength}{1pt}%
\definecolor{ink}{RGB}{24,68,113}%
\definecolor{rust}{RGB}{170,60,22}%
\definecolor{band}{RGB}{219,236,232}%
\resizebox{\linewidth}{!}{%
\begin{picture}(455,208)%
\put(265.69,39.00){\color{band}\rule{81.43pt}{144.00pt}}%
{\color{black!21}\linethickness{0.42pt}\Line(45.00,39.00)(441.00,39.00)}%
\put(40.00,39.00){\makebox(0,0)[r]{\color{black}\fontsize{11}{13}\selectfont 0.125}}%
{\color{black!21}\linethickness{0.42pt}\Line(45.00,67.80)(441.00,67.80)}%
\put(40.00,67.80){\makebox(0,0)[r]{\color{black}\fontsize{11}{13}\selectfont 0.175}}%
{\color{black!21}\linethickness{0.42pt}\Line(45.00,96.60)(441.00,96.60)}%
\put(40.00,96.60){\makebox(0,0)[r]{\color{black}\fontsize{11}{13}\selectfont 0.225}}%
{\color{black!21}\linethickness{0.42pt}\Line(45.00,125.40)(441.00,125.40)}%
\put(40.00,125.40){\makebox(0,0)[r]{\color{black}\fontsize{11}{13}\selectfont 0.275}}%
{\color{black!21}\linethickness{0.42pt}\Line(45.00,154.20)(441.00,154.20)}%
\put(40.00,154.20){\makebox(0,0)[r]{\color{black}\fontsize{11}{13}\selectfont 0.325}}%
{\color{black!21}\linethickness{0.42pt}\Line(45.00,183.00)(441.00,183.00)}%
\put(40.00,183.00){\makebox(0,0)[r]{\color{black}\fontsize{11}{13}\selectfont 0.375}}%
{\color{black!50}\linethickness{0.42pt}\Line(45.00,36.00)(45.00,39.00)}%
\put(45.00,26.00){\makebox(0,0)[]{\color{black}\fontsize{11}{13}\selectfont 0.0}}%
{\color{black!50}\linethickness{0.42pt}\Line(124.20,36.00)(124.20,39.00)}%
\put(124.20,26.00){\makebox(0,0)[]{\color{black}\fontsize{11}{13}\selectfont 0.2}}%
{\color{black!50}\linethickness{0.42pt}\Line(203.40,36.00)(203.40,39.00)}%
\put(203.40,26.00){\makebox(0,0)[]{\color{black}\fontsize{11}{13}\selectfont 0.4}}%
{\color{black!50}\linethickness{0.42pt}\Line(282.60,36.00)(282.60,39.00)}%
\put(282.60,26.00){\makebox(0,0)[]{\color{black}\fontsize{11}{13}\selectfont 0.6}}%
{\color{black!50}\linethickness{0.42pt}\Line(361.80,36.00)(361.80,39.00)}%
\put(361.80,26.00){\makebox(0,0)[]{\color{black}\fontsize{11}{13}\selectfont 0.8}}%
{\color{black!50}\linethickness{0.42pt}\Line(441.00,36.00)(441.00,39.00)}%
\put(441.00,26.00){\makebox(0,0)[]{\color{black}\fontsize{11}{13}\selectfont 1.0}}%
{\color{black!50}\linethickness{0.42pt}\Line(45.00,39.00)(441.00,39.00)}%
\put(243.00,7.15){\makebox(0,0)[]{\color{black}\fontsize{11}{13}\selectfont Probability $p$ of the later maturity}}%
{\color{ink}\linethickness{1.35pt}\Line(45.00,39.00)(48.96,39.00)}%
{\color{ink}\linethickness{1.35pt}\Line(48.96,39.00)(52.92,39.00)}%
{\color{ink}\linethickness{1.35pt}\Line(52.92,39.00)(56.88,39.01)}%
{\color{ink}\linethickness{1.35pt}\Line(56.88,39.01)(60.84,39.02)}%
{\color{ink}\linethickness{1.35pt}\Line(60.84,39.02)(64.80,39.03)}%
{\color{ink}\linethickness{1.35pt}\Line(64.80,39.03)(68.76,39.06)}%
{\color{ink}\linethickness{1.35pt}\Line(68.76,39.06)(72.72,39.09)}%
{\color{ink}\linethickness{1.35pt}\Line(72.72,39.09)(76.68,39.14)}%
{\color{ink}\linethickness{1.35pt}\Line(76.68,39.14)(80.64,39.20)}%
{\color{ink}\linethickness{1.35pt}\Line(80.64,39.20)(84.60,39.27)}%
{\color{ink}\linethickness{1.35pt}\Line(84.60,39.27)(88.56,39.36)}%
{\color{ink}\linethickness{1.35pt}\Line(88.56,39.36)(92.52,39.47)}%
{\color{ink}\linethickness{1.35pt}\Line(92.52,39.47)(96.48,39.60)}%
{\color{ink}\linethickness{1.35pt}\Line(96.48,39.60)(100.44,39.74)}%
{\color{ink}\linethickness{1.35pt}\Line(100.44,39.74)(104.40,39.91)}%
{\color{ink}\linethickness{1.35pt}\Line(104.40,39.91)(108.36,40.10)}%
{\color{ink}\linethickness{1.35pt}\Line(108.36,40.10)(112.32,40.31)}%
{\color{ink}\linethickness{1.35pt}\Line(112.32,40.31)(116.28,40.54)}%
{\color{ink}\linethickness{1.35pt}\Line(116.28,40.54)(120.24,40.81)}%
{\color{ink}\linethickness{1.35pt}\Line(120.24,40.81)(124.20,41.10)}%
{\color{ink}\linethickness{1.35pt}\Line(124.20,41.10)(128.16,41.41)}%
{\color{ink}\linethickness{1.35pt}\Line(128.16,41.41)(132.12,41.76)}%
{\color{ink}\linethickness{1.35pt}\Line(132.12,41.76)(136.08,42.13)}%
{\color{ink}\linethickness{1.35pt}\Line(136.08,42.13)(140.04,42.54)}%
{\color{ink}\linethickness{1.35pt}\Line(140.04,42.54)(144.00,42.98)}%
{\color{ink}\linethickness{1.35pt}\Line(144.00,42.98)(147.96,43.45)}%
{\color{ink}\linethickness{1.35pt}\Line(147.96,43.45)(151.92,43.95)}%
{\color{ink}\linethickness{1.35pt}\Line(151.92,43.95)(155.88,44.49)}%
{\color{ink}\linethickness{1.35pt}\Line(155.88,44.49)(159.84,45.07)}%
{\color{ink}\linethickness{1.35pt}\Line(159.84,45.07)(163.80,45.67)}%
{\color{ink}\linethickness{1.35pt}\Line(163.80,45.67)(167.76,46.32)}%
{\color{ink}\linethickness{1.35pt}\Line(167.76,46.32)(171.72,47.00)}%
{\color{ink}\linethickness{1.35pt}\Line(171.72,47.00)(175.68,47.72)}%
{\color{ink}\linethickness{1.35pt}\Line(175.68,47.72)(179.64,48.48)}%
{\color{ink}\linethickness{1.35pt}\Line(179.64,48.48)(183.60,49.27)}%
{\color{ink}\linethickness{1.35pt}\Line(183.60,49.27)(187.56,50.11)}%
{\color{ink}\linethickness{1.35pt}\Line(187.56,50.11)(191.52,50.98)}%
{\color{ink}\linethickness{1.35pt}\Line(191.52,50.98)(195.48,51.90)}%
{\color{ink}\linethickness{1.35pt}\Line(195.48,51.90)(199.44,52.85)}%
{\color{ink}\linethickness{1.35pt}\Line(199.44,52.85)(203.40,53.85)}%
{\color{ink}\linethickness{1.35pt}\Line(203.40,53.85)(207.36,54.89)}%
{\color{ink}\linethickness{1.35pt}\Line(207.36,54.89)(211.32,55.97)}%
{\color{ink}\linethickness{1.35pt}\Line(211.32,55.97)(215.28,57.09)}%
{\color{ink}\linethickness{1.35pt}\Line(215.28,57.09)(219.24,58.25)}%
{\color{ink}\linethickness{1.35pt}\Line(219.24,58.25)(223.20,59.46)}%
{\color{ink}\linethickness{1.35pt}\Line(223.20,59.46)(227.16,60.70)}%
{\color{ink}\linethickness{1.35pt}\Line(227.16,60.70)(231.12,61.99)}%
{\color{ink}\linethickness{1.35pt}\Line(231.12,61.99)(235.08,63.33)}%
{\color{ink}\linethickness{1.35pt}\Line(235.08,63.33)(239.04,64.70)}%
{\color{ink}\linethickness{1.35pt}\Line(239.04,64.70)(243.00,66.12)}%
{\color{ink}\linethickness{1.35pt}\Line(243.00,66.12)(246.96,67.58)}%
{\color{ink}\linethickness{1.35pt}\Line(246.96,67.58)(250.92,69.09)}%
{\color{ink}\linethickness{1.35pt}\Line(250.92,69.09)(254.88,70.63)}%
{\color{ink}\linethickness{1.35pt}\Line(254.88,70.63)(258.84,72.22)}%
{\color{ink}\linethickness{1.35pt}\Line(258.84,72.22)(262.80,73.86)}%
{\color{ink}\linethickness{1.35pt}\Line(262.80,73.86)(265.69,75.07)}%
{\color{ink}\linethickness{1.35pt}\Line(265.69,75.07)(266.76,75.53)}%
{\color{ink}\linethickness{1.35pt}\Line(266.76,75.53)(270.72,77.25)}%
{\color{ink}\linethickness{1.35pt}\Line(270.72,77.25)(274.68,79.01)}%
{\color{ink}\linethickness{1.35pt}\Line(274.68,79.01)(278.64,80.81)}%
{\color{ink}\linethickness{1.35pt}\Line(278.64,80.81)(282.60,82.65)}%
{\color{ink}\linethickness{1.35pt}\Line(282.60,82.65)(286.56,84.53)}%
{\color{ink}\linethickness{1.35pt}\Line(286.56,84.53)(290.52,86.46)}%
{\color{ink}\linethickness{1.35pt}\Line(290.52,86.46)(294.48,88.42)}%
{\color{ink}\linethickness{1.35pt}\Line(294.48,88.42)(298.44,90.43)}%
{\color{ink}\linethickness{1.35pt}\Line(298.44,90.43)(302.40,92.47)}%
{\color{ink}\linethickness{1.35pt}\Line(302.40,92.47)(306.36,94.56)}%
{\color{ink}\linethickness{1.35pt}\Line(306.36,94.56)(310.32,96.68)}%
{\color{ink}\linethickness{1.35pt}\Line(310.32,96.68)(314.28,98.84)}%
{\color{ink}\linethickness{1.35pt}\Line(314.28,98.84)(318.24,101.04)}%
{\color{ink}\linethickness{1.35pt}\Line(318.24,101.04)(322.20,103.27)}%
{\color{ink}\linethickness{1.35pt}\Line(322.20,103.27)(326.16,105.55)}%
{\color{ink}\linethickness{1.35pt}\Line(326.16,105.55)(330.12,107.85)}%
{\color{ink}\linethickness{1.35pt}\Line(330.12,107.85)(334.08,110.19)}%
{\color{ink}\linethickness{1.35pt}\Line(334.08,110.19)(338.04,112.57)}%
{\color{ink}\linethickness{1.35pt}\Line(338.04,112.57)(342.00,114.98)}%
{\color{ink}\linethickness{1.35pt}\Line(342.00,114.98)(345.96,117.42)}%
{\color{ink}\linethickness{1.35pt}\Line(345.96,117.42)(347.12,118.14)}%
{\color{ink}\linethickness{1.35pt}\Line(347.12,118.14)(349.92,119.89)}%
{\color{ink}\linethickness{1.35pt}\Line(349.92,119.89)(353.88,122.40)}%
{\color{ink}\linethickness{1.35pt}\Line(353.88,122.40)(357.84,124.93)}%
{\color{ink}\linethickness{1.35pt}\Line(357.84,124.93)(361.80,127.50)}%
{\color{ink}\linethickness{1.35pt}\Line(361.80,127.50)(365.76,130.09)}%
{\color{ink}\linethickness{1.35pt}\Line(365.76,130.09)(369.72,132.70)}%
{\color{ink}\linethickness{1.35pt}\Line(369.72,132.70)(373.68,135.35)}%
{\color{ink}\linethickness{1.35pt}\Line(373.68,135.35)(377.64,138.02)}%
{\color{ink}\linethickness{1.35pt}\Line(377.64,138.02)(381.60,140.71)}%
{\color{ink}\linethickness{1.35pt}\Line(381.60,140.71)(385.56,143.42)}%
{\color{ink}\linethickness{1.35pt}\Line(385.56,143.42)(389.52,146.16)}%
{\color{ink}\linethickness{1.35pt}\Line(389.52,146.16)(393.48,148.91)}%
{\color{ink}\linethickness{1.35pt}\Line(393.48,148.91)(397.44,151.68)}%
{\color{ink}\linethickness{1.35pt}\Line(397.44,151.68)(401.40,154.47)}%
{\color{ink}\linethickness{1.35pt}\Line(401.40,154.47)(405.36,157.28)}%
{\color{ink}\linethickness{1.35pt}\Line(405.36,157.28)(409.32,160.10)}%
{\color{ink}\linethickness{1.35pt}\Line(409.32,160.10)(413.28,162.93)}%
{\color{ink}\linethickness{1.35pt}\Line(413.28,162.93)(417.24,165.78)}%
{\color{ink}\linethickness{1.35pt}\Line(417.24,165.78)(421.20,168.63)}%
{\color{ink}\linethickness{1.35pt}\Line(421.20,168.63)(425.16,171.50)}%
{\color{ink}\linethickness{1.35pt}\Line(425.16,171.50)(429.12,174.37)}%
{\color{ink}\linethickness{1.35pt}\Line(429.12,174.37)(433.08,177.24)}%
{\color{ink}\linethickness{1.35pt}\Line(433.08,177.24)(437.04,180.12)}%
{\color{ink}\linethickness{1.35pt}\Line(437.04,180.12)(441.00,183.00)}%
\put(265.69,75.07){\color{ink}\circle*{4.7}}%
\put(270.69,60.11){\makebox(0,0)[l]{\color{ink}\fontsize{11}{13}\selectfont 0.18763}}%
{\color{rust}\linethickness{1.35pt}\Line(45.00,39.00)(48.96,41.88)}%
{\color{rust}\linethickness{1.35pt}\Line(48.96,41.88)(52.92,44.76)}%
{\color{rust}\linethickness{1.35pt}\Line(52.92,44.76)(56.88,47.63)}%
{\color{rust}\linethickness{1.35pt}\Line(56.88,47.63)(60.84,50.50)}%
{\color{rust}\linethickness{1.35pt}\Line(60.84,50.50)(64.80,53.37)}%
{\color{rust}\linethickness{1.35pt}\Line(64.80,53.37)(68.76,56.22)}%
{\color{rust}\linethickness{1.35pt}\Line(68.76,56.22)(72.72,59.07)}%
{\color{rust}\linethickness{1.35pt}\Line(72.72,59.07)(76.68,61.90)}%
{\color{rust}\linethickness{1.35pt}\Line(76.68,61.90)(80.64,64.72)}%
{\color{rust}\linethickness{1.35pt}\Line(80.64,64.72)(84.60,67.53)}%
{\color{rust}\linethickness{1.35pt}\Line(84.60,67.53)(88.56,70.32)}%
{\color{rust}\linethickness{1.35pt}\Line(88.56,70.32)(92.52,73.09)}%
{\color{rust}\linethickness{1.35pt}\Line(92.52,73.09)(96.48,75.84)}%
{\color{rust}\linethickness{1.35pt}\Line(96.48,75.84)(100.44,78.58)}%
{\color{rust}\linethickness{1.35pt}\Line(100.44,78.58)(104.40,81.29)}%
{\color{rust}\linethickness{1.35pt}\Line(104.40,81.29)(108.36,83.98)}%
{\color{rust}\linethickness{1.35pt}\Line(108.36,83.98)(112.32,86.65)}%
{\color{rust}\linethickness{1.35pt}\Line(112.32,86.65)(116.28,89.30)}%
{\color{rust}\linethickness{1.35pt}\Line(116.28,89.30)(120.24,91.91)}%
{\color{rust}\linethickness{1.35pt}\Line(120.24,91.91)(124.20,94.50)}%
{\color{rust}\linethickness{1.35pt}\Line(124.20,94.50)(128.16,97.07)}%
{\color{rust}\linethickness{1.35pt}\Line(128.16,97.07)(132.12,99.60)}%
{\color{rust}\linethickness{1.35pt}\Line(132.12,99.60)(136.08,102.11)}%
{\color{rust}\linethickness{1.35pt}\Line(136.08,102.11)(140.04,104.58)}%
{\color{rust}\linethickness{1.35pt}\Line(140.04,104.58)(144.00,107.02)}%
{\color{rust}\linethickness{1.35pt}\Line(144.00,107.02)(147.96,109.43)}%
{\color{rust}\linethickness{1.35pt}\Line(147.96,109.43)(151.92,111.81)}%
{\color{rust}\linethickness{1.35pt}\Line(151.92,111.81)(155.88,114.15)}%
{\color{rust}\linethickness{1.35pt}\Line(155.88,114.15)(159.84,116.45)}%
{\color{rust}\linethickness{1.35pt}\Line(159.84,116.45)(163.80,118.73)}%
{\color{rust}\linethickness{1.35pt}\Line(163.80,118.73)(167.76,120.96)}%
{\color{rust}\linethickness{1.35pt}\Line(167.76,120.96)(171.72,123.16)}%
{\color{rust}\linethickness{1.35pt}\Line(171.72,123.16)(175.68,125.32)}%
{\color{rust}\linethickness{1.35pt}\Line(175.68,125.32)(179.64,127.44)}%
{\color{rust}\linethickness{1.35pt}\Line(179.64,127.44)(183.60,129.53)}%
{\color{rust}\linethickness{1.35pt}\Line(183.60,129.53)(187.56,131.57)}%
{\color{rust}\linethickness{1.35pt}\Line(187.56,131.57)(191.52,133.58)}%
{\color{rust}\linethickness{1.35pt}\Line(191.52,133.58)(195.48,135.54)}%
{\color{rust}\linethickness{1.35pt}\Line(195.48,135.54)(199.44,137.47)}%
{\color{rust}\linethickness{1.35pt}\Line(199.44,137.47)(203.40,139.35)}%
{\color{rust}\linethickness{1.35pt}\Line(203.40,139.35)(207.36,141.19)}%
{\color{rust}\linethickness{1.35pt}\Line(207.36,141.19)(211.32,142.99)}%
{\color{rust}\linethickness{1.35pt}\Line(211.32,142.99)(215.28,144.75)}%
{\color{rust}\linethickness{1.35pt}\Line(215.28,144.75)(219.24,146.47)}%
{\color{rust}\linethickness{1.35pt}\Line(219.24,146.47)(223.20,148.14)}%
{\color{rust}\linethickness{1.35pt}\Line(223.20,148.14)(227.16,149.78)}%
{\color{rust}\linethickness{1.35pt}\Line(227.16,149.78)(231.12,151.37)}%
{\color{rust}\linethickness{1.35pt}\Line(231.12,151.37)(235.08,152.91)}%
{\color{rust}\linethickness{1.35pt}\Line(235.08,152.91)(239.04,154.42)}%
{\color{rust}\linethickness{1.35pt}\Line(239.04,154.42)(243.00,155.88)}%
{\color{rust}\linethickness{1.35pt}\Line(243.00,155.88)(246.96,157.30)}%
{\color{rust}\linethickness{1.35pt}\Line(246.96,157.30)(250.92,158.67)}%
{\color{rust}\linethickness{1.35pt}\Line(250.92,158.67)(254.88,160.01)}%
{\color{rust}\linethickness{1.35pt}\Line(254.88,160.01)(258.84,161.30)}%
{\color{rust}\linethickness{1.35pt}\Line(258.84,161.30)(262.80,162.54)}%
{\color{rust}\linethickness{1.35pt}\Line(262.80,162.54)(265.69,163.43)}%
{\color{rust}\linethickness{1.35pt}\Line(265.69,163.43)(266.76,163.75)}%
{\color{rust}\linethickness{1.35pt}\Line(266.76,163.75)(270.72,164.91)}%
{\color{rust}\linethickness{1.35pt}\Line(270.72,164.91)(274.68,166.03)}%
{\color{rust}\linethickness{1.35pt}\Line(274.68,166.03)(278.64,167.11)}%
{\color{rust}\linethickness{1.35pt}\Line(278.64,167.11)(282.60,168.15)}%
{\color{rust}\linethickness{1.35pt}\Line(282.60,168.15)(286.56,169.15)}%
{\color{rust}\linethickness{1.35pt}\Line(286.56,169.15)(290.52,170.10)}%
{\color{rust}\linethickness{1.35pt}\Line(290.52,170.10)(294.48,171.02)}%
{\color{rust}\linethickness{1.35pt}\Line(294.48,171.02)(298.44,171.89)}%
{\color{rust}\linethickness{1.35pt}\Line(298.44,171.89)(302.40,172.73)}%
{\color{rust}\linethickness{1.35pt}\Line(302.40,172.73)(306.36,173.52)}%
{\color{rust}\linethickness{1.35pt}\Line(306.36,173.52)(310.32,174.28)}%
{\color{rust}\linethickness{1.35pt}\Line(310.32,174.28)(314.28,175.00)}%
{\color{rust}\linethickness{1.35pt}\Line(314.28,175.00)(318.24,175.68)}%
{\color{rust}\linethickness{1.35pt}\Line(318.24,175.68)(322.20,176.33)}%
{\color{rust}\linethickness{1.35pt}\Line(322.20,176.33)(326.16,176.93)}%
{\color{rust}\linethickness{1.35pt}\Line(326.16,176.93)(330.12,177.51)}%
{\color{rust}\linethickness{1.35pt}\Line(330.12,177.51)(334.08,178.05)}%
{\color{rust}\linethickness{1.35pt}\Line(334.08,178.05)(338.04,178.55)}%
{\color{rust}\linethickness{1.35pt}\Line(338.04,178.55)(342.00,179.02)}%
{\color{rust}\linethickness{1.35pt}\Line(342.00,179.02)(345.96,179.46)}%
{\color{rust}\linethickness{1.35pt}\Line(345.96,179.46)(347.12,179.58)}%
{\color{rust}\linethickness{1.35pt}\Line(347.12,179.58)(349.92,179.87)}%
{\color{rust}\linethickness{1.35pt}\Line(349.92,179.87)(353.88,180.24)}%
{\color{rust}\linethickness{1.35pt}\Line(353.88,180.24)(357.84,180.59)}%
{\color{rust}\linethickness{1.35pt}\Line(357.84,180.59)(361.80,180.90)}%
{\color{rust}\linethickness{1.35pt}\Line(361.80,180.90)(365.76,181.19)}%
{\color{rust}\linethickness{1.35pt}\Line(365.76,181.19)(369.72,181.46)}%
{\color{rust}\linethickness{1.35pt}\Line(369.72,181.46)(373.68,181.69)}%
{\color{rust}\linethickness{1.35pt}\Line(373.68,181.69)(377.64,181.90)}%
{\color{rust}\linethickness{1.35pt}\Line(377.64,181.90)(381.60,182.09)}%
{\color{rust}\linethickness{1.35pt}\Line(381.60,182.09)(385.56,182.26)}%
{\color{rust}\linethickness{1.35pt}\Line(385.56,182.26)(389.52,182.40)}%
{\color{rust}\linethickness{1.35pt}\Line(389.52,182.40)(393.48,182.53)}%
{\color{rust}\linethickness{1.35pt}\Line(393.48,182.53)(397.44,182.64)}%
{\color{rust}\linethickness{1.35pt}\Line(397.44,182.64)(401.40,182.73)}%
{\color{rust}\linethickness{1.35pt}\Line(401.40,182.73)(405.36,182.80)}%
{\color{rust}\linethickness{1.35pt}\Line(405.36,182.80)(409.32,182.86)}%
{\color{rust}\linethickness{1.35pt}\Line(409.32,182.86)(413.28,182.91)}%
{\color{rust}\linethickness{1.35pt}\Line(413.28,182.91)(417.24,182.94)}%
{\color{rust}\linethickness{1.35pt}\Line(417.24,182.94)(421.20,182.97)}%
{\color{rust}\linethickness{1.35pt}\Line(421.20,182.97)(425.16,182.98)}%
{\color{rust}\linethickness{1.35pt}\Line(425.16,182.98)(429.12,182.99)}%
{\color{rust}\linethickness{1.35pt}\Line(429.12,182.99)(433.08,183.00)}%
{\color{rust}\linethickness{1.35pt}\Line(433.08,183.00)(437.04,183.00)}%
{\color{rust}\linethickness{1.35pt}\Line(437.04,183.00)(441.00,183.00)}%
\put(347.12,179.58){\color{rust}\circle*{4.7}}%
\put(352.12,164.62){\makebox(0,0)[l]{\color{rust}\fontsize{11}{13}\selectfont 0.36906}}%
\put(45.00,200.30){\makebox(0,0)[l]{\color{black}\fontsize{11}{13}\selectfont Coupon value}}%
\put(306.40,200.30){\makebox(0,0)[]{\color{black}\fontsize{11}{13}\selectfont Feasible $p$}}%
\put(142.02,142.68){\makebox(0,0)[]{\color{rust}\fontsize{11}{13}\selectfont Seller $U_+$}}%
\put(159.84,80.47){\makebox(0,0)[]{\color{ink}\fontsize{11}{13}\selectfont Buyer $U_-$}}%
\end{picture}%
}%
\endgroup
\caption{Coupon prices and the probability of late expiry}\label{fig:coupon}
\end{figure}

Figure~\ref{fig:coupon} shades the feasible interval $[p_-,p_+]$ and marks the two prices. To see why the effects on the buyer and seller differ, differentiate~\eqref{eq:empgauss} for $0<p<1$ to obtain
\[
 U_\pm'(p)=(r_2-r_1)\Phi\!\left(\pm\Phi^{-1}(1-p)\sqrt{s/(B-s)}\right).
\]
For $p>1/2$ the lower price increases faster than the upper price. At $p_+$ the seller has already assigned most of the high stock outcomes to the late date. Relative to stock and cash the quotes raise the buyer's price by $.06263$ and lower the seller's by only $.00594$.

\begin{table}[!htb]\centering
\normalsize\setlength{\tabcolsep}{2pt}\renewcommand{\arraystretch}{1.02}
\caption{Coupon prices by instrument and tenor}\label{tab:groups}\par\smallskip
\begin{tabular*}{\linewidth}{@{\extracolsep{\fill}}lrrrr@{}}\toprule
Instruments & $p_{\min}$ & $p_{\max}$ & Buyer & Seller\\\midrule
Stock and cash & .00000 & 1.00000 & .12500 & .37500\\
Both swaps only & .00000 & .91219 & .12500 & .37468\\
Both straddles only & .00000 & .79059 & .12500 & .37085\\
December 2010 only & .00000 & 1.00000 & .12500 & .37500\\
December 2009 only & .55729 & .76293 & .18763 & .36906\\
Both tenors & .55729 & .76293 & .18763 & .36906\\\midrule
Both tenors, $e=.01$ & .52908 & .76627 & .17967 & .36930\\
Both tenors, $e=.05$ & .41620 & .77966 & .15374 & .37019\\\bottomrule
\end{tabular*}
\end{table}

In Table~\ref{tab:groups} each tenor includes its swap and straddle unless indicated otherwise. The last two rows allow $1-e\le\E Z_j\le1+e$ at both tenors. We solve~\eqref{eq:massLP} with HiGHS in SciPy, checking primal and dual feasibility and the duality gap to $10^{-8}$, and evaluate~\eqref{eq:empgauss} by adaptive quadrature. The near swap and straddle together account for the entire increase in the lower price. Neither swaps alone nor straddles alone raise it. Allowing a $5\%$ deviation in the normalized swap means removes more than half of this increase.

Keeping the lower volatility at $20\%$, upper volatilities of $65\%$ and $75\%$ give intervals $[.23943,.36407]$ and $[.15994,.37159]$, respectively, after recomputing $s$ and the feasible probabilities. The bounds $[22\%,65\%]$ are inconsistent with the quotes. For the corresponding $l_2,u_1$, the chord of $|z-1|$ on $[l_2,u_1]$ and $\E Z_1=1$ imply
\[
 \E|Z_1-1|\le 2(1-l_2)(u_1-1)/(u_1-l_2)<.703<b_1.
\]

\subsection{A finite-grid hedge and a check of calibration}

For the February coupon we can dispense with the mesh bound in Theorem~\ref{thm:portfoliolimit}. On every common finite grid containing both settlements the sampled hedging interval is
\begin{equation}\label{eq:allgrids}
 [r_1/2,r_2/2]=[.125,.375].
\end{equation}
The hedge inequality alone gives this interval. We check the existence of calibrated models separately below.

Take either pure maturity $r_i$ and use the constant variance rate $B/r_i$ up to expiry. Put $Y_*=Y/\kappa_1$, where $Y$ sums the squares of completed log returns. These returns are independent. Over an interval of variance $a$ the return has law $N(-a/2,a)$, so its square has mean $a+a^2/4$ and variance $2a^2+a^3$. The increments $a$ sum to at most $B$. Thus, writing $m=\E Y_*$,
\[
 m\le(B+B^2/4)/\kappa_1<.48,\qquad
 \E[(Y_*)^2]\le m^2+(2B^2+B^3)/\kappa_1^2<.70.
\]
We construct $U\ge Y_*$ with $\E U=1$ and $\E|U-1|=.74$, a price inside both normalized straddle spreads. First take
\[
 U_0=Y_*+c(1-Y_*)^+,\qquad
 c=(1-m)/\E(1-Y_*)^+\in[0,1].
\]
Then $\E U_0=1$ and $\E|U_0-1|=2\E(Y_*-1)^+\le\E[(Y_*)^2]/2<.35$. Next take $U_1=Y_*+10(1-m)\one_E$ with an independent event of probability $.1$. This also has mean one, while $\E|U_1-1|=2\E(1-U_1)^+\ge1.8(1-m)>.74$. An independent mixture gives $U$.

The pair $(\kappa_1 U,\kappa_2 U)$ is nondecreasing and starts at or above $Y$. It is therefore admissible in the infimum~\eqref{eq:discretereserve}. For all $\theta\in\Theta$,
\[
 \E l_\theta(Y)\le\theta\cdot(1,1,.74,.74)\le q(\theta).
\]
Taking expectations in~\eqref{eq:residual} on the late branch for $H$ and the early branch for $-H$ proves the necessary bounds in~\eqref{eq:allgrids}. Stock and cash attain the bounds in the sense of the infimum by Lemma~\ref{lem:lag} and continuous approximation. The auxiliary pair only bounds the guaranteed receipt. It need not have the distribution of sampled variance in any stock model.

To check actual calibration, use the fixings $i/f$ strictly between zero and $T_2$, together with $0,T_1,T_2$. On each of three deterministic paths take rate $B/r$ up to $r$, followed by rates $h$ through $T_1$ and $j$ through $T_2$. Use
\[
 (r,h,j)\in\{(.75,.06,.47),\, (.25,.49,.30),\, (.75,.07,.06)\}.
\]
We chose these paths by searching over admissible rates and held them fixed across frequencies. For path $i$ and expiry $k$ let $m_{ik},v_{ik}$ be the mean and variance of $\widehat A_{T_k}/\kappa_k$. Summing the two Gaussian moment formulas over the fixing intervals gives these quantities after division by $\kappa_k$ and $\kappa_k^2$, respectively. Solve $\sum_i w_i=1$, $\sum_i w_i m_{ik}=1$ for $k=1,2$. The weights are positive at all six frequencies. For the independent initial mixture, Jensen's and Cauchy--Schwarz inequalities give
\begin{equation}\label{eq:enclosures}
 \sum_i w_i|m_{ik}-1|
 \le \E\left|\widehat A_{T_k}/\kappa_k-1\right|
 \le\sum_i w_i\sqrt{(m_{ik}-1)^2+v_{ik}}.
\end{equation}

\begin{figure}[!htb]\centering
\begingroup%
\setlength{\unitlength}{1pt}%
\definecolor{ink}{RGB}{24,68,113}%
\definecolor{rust}{RGB}{170,60,22}%
\definecolor{band}{RGB}{219,236,232}%
\resizebox{\linewidth}{!}{%
\begin{picture}(455,183)%
\put(39.00,51.90){\color{band}\rule{193.00pt}{43.86pt}}%
{\color{black!22}\linethickness{0.42pt}\Line(39.00,46.00)(232.00,46.00)}%
\put(35.00,46.00){\makebox(0,0)[r]{\color{black}\fontsize{11}{13}\selectfont 0.70}}%
{\color{black!22}\linethickness{0.42pt}\Line(39.00,81.00)(232.00,81.00)}%
\put(35.00,81.00){\makebox(0,0)[r]{\color{black}\fontsize{11}{13}\selectfont 0.75}}%
{\color{black!22}\linethickness{0.42pt}\Line(39.00,116.00)(232.00,116.00)}%
\put(35.00,116.00){\makebox(0,0)[r]{\color{black}\fontsize{11}{13}\selectfont 0.80}}%
{\color{black!22}\linethickness{0.42pt}\Line(39.00,151.00)(232.00,151.00)}%
\put(35.00,151.00){\makebox(0,0)[r]{\color{black}\fontsize{11}{13}\selectfont 0.85}}%
{\color{black!53}\linethickness{0.55pt}\Line(39.00,51.90)(232.00,51.90)}%
{\color{black!53}\linethickness{0.55pt}\Line(39.00,95.76)(232.00,95.76)}%
\put(135.50,175.08){\makebox(0,0)[]{\color{black}\fontsize{11}{13}\selectfont December 2009}}%
{\color{rust}\linethickness{1.45pt}\Line(55.08,63.38)(55.08,152.14)}%
{\color{rust}\linethickness{1.05pt}\Line(51.48,63.38)(58.68,63.38)}%
{\color{rust}\linethickness{1.05pt}\Line(51.48,152.14)(58.68,152.14)}%
\put(55.08,26.00){\makebox(0,0)[]{\color{black}\fontsize{11}{13}\selectfont 12}}%
{\color{rust}\linethickness{1.45pt}\Line(87.25,62.83)(87.25,106.33)}%
{\color{rust}\linethickness{1.05pt}\Line(83.65,62.83)(90.85,62.83)}%
{\color{rust}\linethickness{1.05pt}\Line(83.65,106.33)(90.85,106.33)}%
\put(87.25,26.00){\makebox(0,0)[]{\color{black}\fontsize{11}{13}\selectfont 26}}%
{\color{ink}\linethickness{1.45pt}\Line(119.42,62.59)(119.42,85.09)}%
{\color{ink}\linethickness{1.05pt}\Line(115.82,62.59)(123.02,62.59)}%
{\color{ink}\linethickness{1.05pt}\Line(115.82,85.09)(123.02,85.09)}%
\put(119.42,26.00){\makebox(0,0)[]{\color{black}\fontsize{11}{13}\selectfont 52}}%
{\color{ink}\linethickness{1.45pt}\Line(151.58,62.44)(151.58,71.87)}%
{\color{ink}\linethickness{1.05pt}\Line(147.98,62.44)(155.18,62.44)}%
{\color{ink}\linethickness{1.05pt}\Line(147.98,71.87)(155.18,71.87)}%
\put(151.58,26.00){\makebox(0,0)[]{\color{black}\fontsize{11}{13}\selectfont 126}}%
{\color{ink}\linethickness{1.45pt}\Line(183.75,62.38)(183.75,67.14)}%
{\color{ink}\linethickness{1.05pt}\Line(180.15,62.38)(187.35,62.38)}%
{\color{ink}\linethickness{1.05pt}\Line(180.15,67.14)(187.35,67.14)}%
\put(183.75,26.00){\makebox(0,0)[]{\color{black}\fontsize{11}{13}\selectfont 252}}%
{\color{ink}\linethickness{1.45pt}\Line(215.92,62.36)(215.92,64.74)}%
{\color{ink}\linethickness{1.05pt}\Line(212.32,62.36)(219.52,62.36)}%
{\color{ink}\linethickness{1.05pt}\Line(212.32,64.74)(219.52,64.74)}%
\put(215.92,26.00){\makebox(0,0)[]{\color{black}\fontsize{11}{13}\selectfont 504}}%
{\color{black!50}\linethickness{0.42pt}\Line(39.00,39.00)(232.00,39.00)}%
\put(258.00,46.89){\color{band}\rule{193.00pt}{58.48pt}}%
{\color{black!22}\linethickness{0.42pt}\Line(258.00,46.00)(451.00,46.00)}%
{\color{black!22}\linethickness{0.42pt}\Line(258.00,81.00)(451.00,81.00)}%
{\color{black!22}\linethickness{0.42pt}\Line(258.00,116.00)(451.00,116.00)}%
{\color{black!22}\linethickness{0.42pt}\Line(258.00,151.00)(451.00,151.00)}%
{\color{black!53}\linethickness{0.55pt}\Line(258.00,46.89)(451.00,46.89)}%
{\color{black!53}\linethickness{0.55pt}\Line(258.00,105.37)(451.00,105.37)}%
\put(354.50,175.08){\makebox(0,0)[]{\color{black}\fontsize{11}{13}\selectfont December 2010}}%
{\color{rust}\linethickness{1.45pt}\Line(274.08,72.45)(274.08,120.27)}%
{\color{rust}\linethickness{1.05pt}\Line(270.48,72.45)(277.68,72.45)}%
{\color{rust}\linethickness{1.05pt}\Line(270.48,120.27)(277.68,120.27)}%
\put(274.08,26.00){\makebox(0,0)[]{\color{black}\fontsize{11}{13}\selectfont 12}}%
{\color{ink}\linethickness{1.45pt}\Line(306.25,71.64)(306.25,94.86)}%
{\color{ink}\linethickness{1.05pt}\Line(302.65,71.64)(309.85,71.64)}%
{\color{ink}\linethickness{1.05pt}\Line(302.65,94.86)(309.85,94.86)}%
\put(306.25,26.00){\makebox(0,0)[]{\color{black}\fontsize{11}{13}\selectfont 26}}%
{\color{ink}\linethickness{1.45pt}\Line(338.42,71.28)(338.42,83.23)}%
{\color{ink}\linethickness{1.05pt}\Line(334.82,71.28)(342.02,71.28)}%
{\color{ink}\linethickness{1.05pt}\Line(334.82,83.23)(342.02,83.23)}%
\put(338.42,26.00){\makebox(0,0)[]{\color{black}\fontsize{11}{13}\selectfont 52}}%
{\color{ink}\linethickness{1.45pt}\Line(370.58,71.06)(370.58,76.05)}%
{\color{ink}\linethickness{1.05pt}\Line(366.98,71.06)(374.18,71.06)}%
{\color{ink}\linethickness{1.05pt}\Line(366.98,76.05)(374.18,76.05)}%
\put(370.58,26.00){\makebox(0,0)[]{\color{black}\fontsize{11}{13}\selectfont 126}}%
{\color{ink}\linethickness{1.45pt}\Line(402.75,70.98)(402.75,73.49)}%
{\color{ink}\linethickness{1.05pt}\Line(399.15,70.98)(406.35,70.98)}%
{\color{ink}\linethickness{1.05pt}\Line(399.15,73.49)(406.35,73.49)}%
\put(402.75,26.00){\makebox(0,0)[]{\color{black}\fontsize{11}{13}\selectfont 252}}%
{\color{ink}\linethickness{1.45pt}\Line(434.92,70.94)(434.92,72.20)}%
{\color{ink}\linethickness{1.05pt}\Line(431.32,70.94)(438.52,70.94)}%
{\color{ink}\linethickness{1.05pt}\Line(431.32,72.20)(438.52,72.20)}%
\put(434.92,26.00){\makebox(0,0)[]{\color{black}\fontsize{11}{13}\selectfont 504}}%
{\color{black!50}\linethickness{0.42pt}\Line(258.00,39.00)(451.00,39.00)}%
\put(245.00,7.15){\makebox(0,0)[]{\color{black}\fontsize{11}{13}\selectfont Scheduled fixings per year}}%
\end{picture}%
}%
\endgroup
\caption{Straddle price bounds by sampling frequency}\label{fig:grids}
\end{figure}
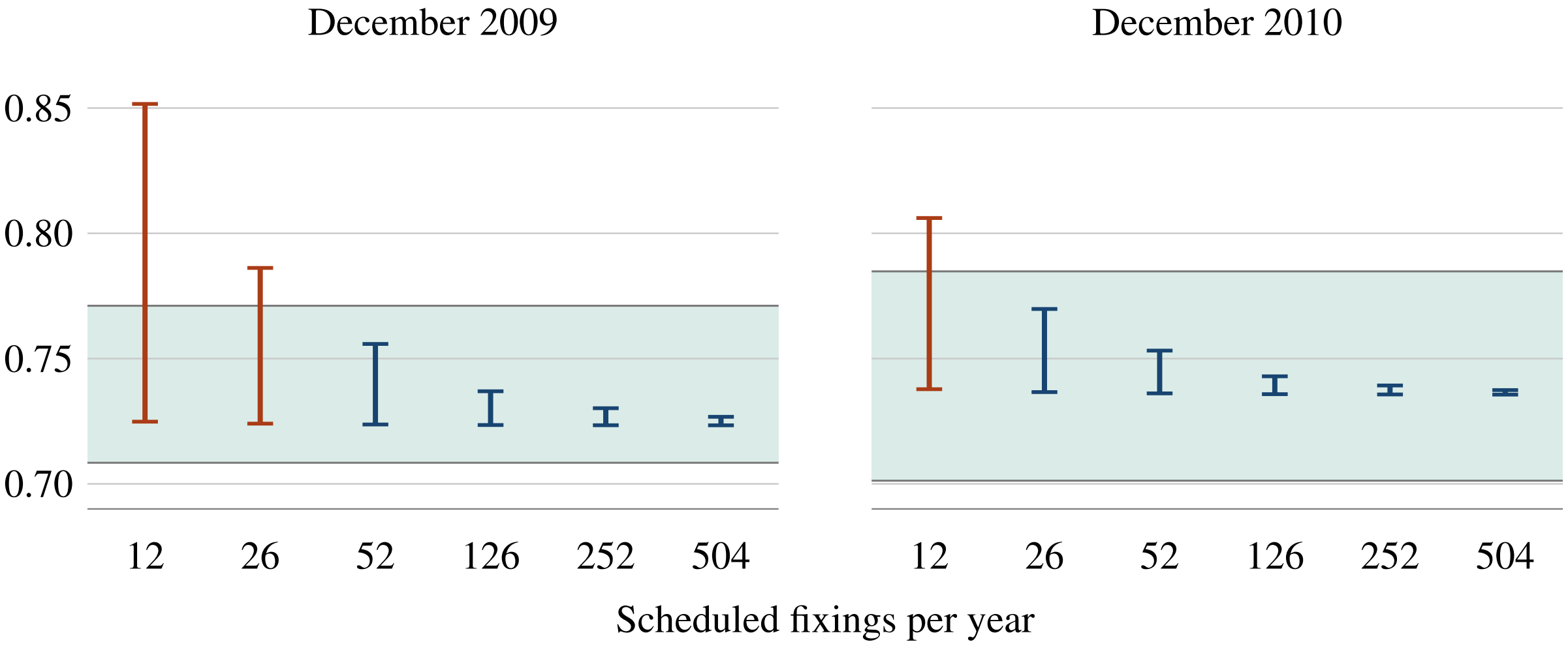

Figure~\ref{fig:grids} shows the bounds in~\eqref{eq:enclosures} as bars and the quoted spreads as shaded bands. At $f=52,126,252,504$ both bars lie within their bands, proving joint feasibility. At $f=252$ the weights are approximately $(.058165,.241903,.699932)$. The straddle bounds, rounded outwards, are $[.72340,.73020]$ and $[.73568,.73928]$. We used rational weights and rounded the square roots upwards to twelve decimal places. Orange bars exceed the ask for the near straddle at $f=12,26$ and the far straddle at $f=12$. The test is inconclusive on these two grids. The grids are illustrative and omit calendar adjustments.

\begingroup
\interlinepenalty=10000
\section{Conclusion}\label{sec:conclusion}

We studied the cost of hedging a variance-budget claim by trading the stock up to expiry and holding variance derivatives to fixed settlement dates. We characterized the dependence between the expiry date and the stock price by describing which maturities can still occur at each point in variance time. For finitely many dates this gives a backward pricing recursion. If the variance derivatives settle at or after the latest possible expiry, their quotes restrict the law of the maturity. Once this law is compatible with the quotes, any model up to expiry with that law admits a calibrated continuation.

The monitoring convention determines how much of the future variance payments the seller can use at expiry. With strictly later settlements and under the interior condition of Theorem~\ref{thm:portfoliolimit}, the largest calibrated expectation converges to the continuous superhedging price as the sampling interval tends to zero. On every sufficiently fine grid, the sampled superhedging price equals the stock-only price. For the February SPX quotes, the nearer swap and straddle together narrow the hedging interval for the equity coupon from $[.125,.375]$ to approximately $[.18763,.36906]$ under continuous monitoring. The wider interval persists on every common finite grid in this example, including the four schedules for which we verified joint calibration.

\par\endgroup

%\section*{Declarations}
%\paragraph{Funding.} This research received no funding.
%\paragraph{Competing interests.} The author declares no competing interests.
%\paragraph{Data availability.} The historical inputs are from \citet[Section~4]{CGMY}. Section~\ref{sec:replay} gives the inputs, model assumptions and calculations for the numerical results.
%\paragraph{Use of AI-assisted tools.} ChatGPT (OpenAI) assisted with drafting and revising the manuscript, exploring mathematical arguments, checking proofs, and writing and checking numerical code. The author is responsible for the mathematical arguments, numerical results and final text.

\setlength{\bibsep}{4pt plus 1pt}

\end{document}